\documentclass[Times,4pt,aps,pra,twocolumn,showpacs,amsmath,amssymb,floatfix,footinbib,superscriptaddress]{revtex4-2}
\usepackage{amsmath,natbib,graphicx,subfigure,amssymb,graphics,amsmath,mathrsfs,CJK,color,comment}
\usepackage{multirow,fancyhdr,color,bm,tabularx,psfrag,geometry,dcolumn,datetime,physics,booktabs}
\usepackage[colorlinks=true,linkcolor=blue,urlcolor=blue,citecolor=blue]{hyperref}
\usepackage{ulem}
\usepackage[mathlines]{lineno}
\def\footnoterule{\kern -1mm \hrule width 5.8cm \kern 2.2mm}
\usepackage{tikz,xcolor,hyperref}
\definecolor{lime}{HTML}{A6CE39}
\DeclareRobustCommand{\orcidicon}{%
    \begin{tikzpicture}
    \draw[lime, fill=lime] (0,0)
    circle [radius=0.16]
    node[white] {{\fontfamily{qag}\selectfont \tiny ID}};\draw[white, fill=white] (-0.0625,0.095)
    circle [radius=0.007];
    \end{tikzpicture}
    \hspace{-2mm}}
\foreach \x in {A, ..., Z}
{\expandafter\xdef\csname orcid\x\endcsname{\noexpand\href{https://orcid.org/\csname orcidauthor\x\endcsname}{\noexpand\orcidicon}}}

\begin{document}
\title{Exceptional-Point-Controlled Mpemba-Like Energy Relaxation \\ in an Open Quantum Battery}
 
\author{Ni-Ya Zhuang}
\affiliation{Center for Quantum Materials and Computational Condensed Matter Physics, Faculty of Science, Kunming University of Science and Technology, Kunming, 650500, PR China}
\author{Shun-Cai Zhao\orcidA{}}
\email[Corresponding author: ]{zsczhao@126.com.}
\affiliation{Center for Quantum Materials and Computational Condensed Matter Physics, Faculty of Science, Kunming University of Science and Technology, Kunming, 650500, PR China}

\begin{abstract}
Environmental dissipation can either reduce energy retention or provide a channel for controlled discharge in quantum batteries. We investigate a triangular bosonic battery composed of two storage resonators coupled through a dissipative pseudomode. Within the rotating-wave approximation and the single-excitation sector, exchange symmetry reduces the dynamics to a decoupled dark mode and an active bright-mode--pseudomode subsystem. Under resonance, the active subsystem exhibits a second-order exceptional point (EP2) and, beyond the EP2, separates into fast- and slow-decaying branches. We evaluate the trace-distance survival probability, battery energy, ergotropy, and instantaneous energy-depletion rate. Comparing resonant and detuned operating points, we find that a resonant battery with a larger initial energy can relax and discharge faster than a less energetic detuned battery, while detuning suppresses pseudomode-mediated energy transfer and favors energy retention. The resulting crossovers in the trace distance, ergotropy, and depletion rate constitute an operating-point-dependent Mpemba-like energetic relaxation inversion. Since the resonant and detuned configurations are governed by different dynamical generators, this behavior differs from the conventional quantum Mpemba effect, which compares initial states evolving under the same dynamical map. Resonant EP operation and off-resonant detuning therefore provide complementary regimes for rapid discharge and energy retention.
\end{abstract}
\date{\today~\currenttime}
\maketitle

\section{Introduction}

Quantum batteries (QBs) store and release work by leveraging quantum-mechanical properties, placing them at the intersection of quantum thermodynamics and nanoscale quantum technologies\cite{PhysRevLett.122.047702,PhysRevLett.129.130602,RevModPhys.96.031001,rkyk-14dj}. Real-world QBs couple unavoidably to their surrounding environments \cite{f591-hx6x,hfrl-kwcd}. Dissipation and decoherence from the environment deplete stored energy and degrade quantum resources, imposing hard bounds on battery charging performance and operational lifetime\cite{PhysRevLett.134.130401,43n6-rnj3}. Open-quantum-battery research must therefore address how to characterize and mitigate such environmental effects. Within this framework, dissipation is not purely detrimental: when combined with coherent coupling and spectral engineering, it can also be used to regulate nonequilibrium relaxation and energy discharge\cite{PhysRevLett.122.210601,PhysRevLett.132.210402}. A particularly counterintuitive possibility is that a state with a larger initial energy or a larger distance from stationarity may relax faster than another state that is initially closer to the stationary state. Such relaxation inversions are closely related to the quantum Mpemba effect (QMPE) \cite{PhysRevLett.134.220402,PhysRevLett.134.220403}, and motivate the search for controllable mechanisms that reshape the relaxation pathways of open quantum batteries.
Recent studies of open QBs have explored several approaches to mitigating environmental effects and controlling their dynamical performance. One major direction concerns the protection of quantum coherence and stored energy\cite{PhysRevLett.132.090401,PhysRevA.102.060201,PhysRevE.100.032107}. By exploiting geometric and spatial symmetries, subradiant states and decoherence-free subspaces (DFSs) have been employed to suppress coupling to environmental decay channels \cite{PhysRevApplied.14.024092,PhysRevLett.134.180401,bv4w-jr6q,8223-zxj4}. Such approaches can substantially reduce energy leakage and preserve quantum resources over extended timescales. However, suppressing dissipation also inhibits the coupling of protected excitations to the environment, which can make their subsequent energy extraction less efficient\cite{PhysRevApplied.14.024092,PRXQuantum.5.030319}. This introduces a trade-off between energy retention and controlled discharge, particularly when rapid energy release is required \cite{PRXQuantum.5.030319,fnv6-yqmk}.

A complementary direction employs auxiliary quantum systems and coherent control to stabilize the extractable work of QBs\cite{8yfq-dcvx} against environmental disturbances. In particular, coherent auxiliary
catalysts have been investigated as a means of dynamically protecting ergotropy from decoherence\cite{PENG2026131462}. These strategies provide additional control over the evolution of stored quantum resources and offer alternatives to purely symmetry-based protection schemes. Nevertheless, their primary objective is to preserve stored ergotropy, whereas the possibility of exploiting environmental dissipation to regulate
the relaxation and discharge dynamics remains a distinct issue. Thus, protecting stored energy and controlling how rapidly that energy can be released represent related but different aspects of open-QB
dynamics.

Another emerging direction concerns nontrivial relaxation inversions in open quantum systems, including the quantum Mpemba effect. Anomalous relaxation
crossings have been investigated in Markovian thermal environments, spin chains, and monitored quantum systems \cite{SONG2026132092,PhysRevLett.133.010402,PhysRevLett.131.080402}. These studies have established that relaxation rates can depend nontrivially on the initial-state composition and on the spectral structure of the underlying dynamics. In particular, non-Hermitian
spectral degeneracies can modify the available relaxation channels and generate critical transient behavior. Much of the existing work, however, characterizes
such effects primarily through state-space measures, including trace distance and relative entropy \cite{PhysRevLett.133.140404}. Their implications for the operational performance of
quantum batteries---in particular, for stored energy, extractable work, and transient energy-release rates---remain comparatively unexplored.

For a conventional QMPE, distinct initial states must evolve under the same dynamical map and exhibit a reversal of their relaxation ordering. A broader energetic question, which is the focus of the present work, is whether a battery operated at a higher-energy working point can nevertheless discharge faster than a less energetic battery operated under different spectral conditions. Addressing this question requires a clear distinction between conventional Mpemba dynamics and relaxation inversions generated by changing the operating point of the device. 

In this work, we investigate exceptional-point-assisted relaxation and energy release in an open quantum battery. We consider a triangularly coupled system
comprising two directly coupled bosonic storage resonators and a central dissipative pseudomode. By transforming the storage modes into bright and dark
modes, we reduce the single-excitation dynamics to a decoupled dark state and an active bright--pseudomode subsystem. Under resonance, the active subsystem
exhibits a second-order exceptional point (EP2) in its effective non-Hermitian spectrum \cite{zjdz-rqqd,PhysRevA.110.022213}.

We compare two charging operating points within the same dissipative architecture: a fully charged resonant battery and an undercharged detuned battery. The two
configurations share the same coupling network and pseudomode dissipation channel, but differ in their storage-mode frequencies and therefore in their spectral
working points. This comparison allows us to examine how resonance and detuning regulate relaxation and energy-transfer processes without changing the coupling network
or the environmental dissipation mechanism. The resonant configuration is chosen at the EP2 condition, thereby providing a critical non-Hermitian spectral
reference for the operating-point comparison. We characterize the resulting dynamics through the trace distance to the vacuum, the battery energy, the ergotropy, and the instantaneous battery-energy depletion rate.

Our results show that a fully charged resonant battery, operated at the EP2 condition, can approach the vacuum faster than an initially less energetic
detuned battery. We refer to this counterintuitive ordering as an operating-point-dependent, Mpemba-like energetic relaxation inversion. Its physical origin is the contrast between resonance-enhanced battery--pseudomode energy exchange and off-resonant suppression of the same transfer channel. Since the resonant and detuned configurations
are governed by different system Hamiltonians and, in general, different dynamical generators, this behavior should be distinguished from the conventional
QMPE defined for different initial states evolving under the same dynamical map.

The remainder of this paper is organized as follows. In Sec.~II, we introduce the model and derive its effective non-Hermitian description in the bright--dark
basis. In Sec.~III, we analyze the exceptional-point spectral structure and its consequences for trace-distance relaxation, ergotropy, and energy depletion under
resonant and detuned operating conditions. Finally, Sec.~IV summarizes the main results and discusses their implications for the spectral control of open quantum
batteries.

\section{Model and Theoretical Formalism}
\label{sec:model}

\begin{figure}[h!]
\includegraphics[height=0.4\linewidth,width=0.75\linewidth]{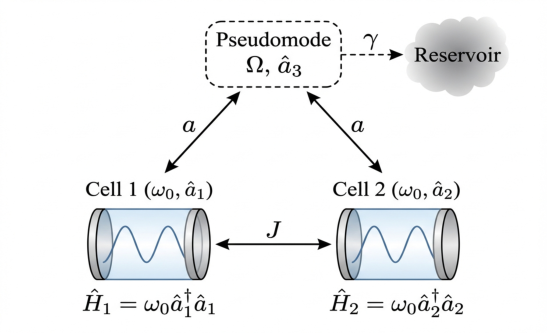}
\caption{Schematic of a triangular coupling configuration comprising two quantum battery storage cells with frequency $\omega_0$ and mutual coupling $J$, symmetrically coupled to a central dissipative
pseudomode with frequency $\Omega$, coupling strength $\alpha$, and decay rate $\gamma$.} \label{fig:qmpe_2sub}
\end{figure}

The Mpemba effect is a nonequilibrium relaxation phenomenon in which a system initially farther from its stationary state can approach that state faster than
another system initially closer to it \cite{EBMpemba_1969,PhysRevResearch.6.033204,Sapui2026ErgotropicMC}. More generally, this notion motivates the study of counterintuitive relaxation orderings in energy-storage
quantum devices. Here, we consider an open quantum battery (QB) with a triangular coupling configuration, as shown in Fig.~\ref{fig:qmpe_2sub}, in which resonance, detuning, and dissipation can be
independently identified as control parameters for the discharge dynamics. The system consists of two identical, directly coupled storage resonators and a central mediating pseudomode \cite{msh1-b1cc}. All three modes are modeled as harmonic resonators, with annihilation (creation) operators $\hat a_j$ ($\hat a_j^\dagger$), where $j=1,2,3$. The storage-cell frequency is $\omega_0$, and the pseudomode frequency is $\Omega$. The pseudomode is coupled to an external zero-temperature Markovian reservoir and undergoes amplitude damping at a population-decay rate $\gamma$ \cite{PhysRevResearch.6.033237,qfkp-jc7s}. This bosonic description provides a consistent framework for the coupled-mode Hamiltonian and its single-excitation dynamics.

Setting $\hbar=1$, the free Hamiltonian is
\begin{equation}
\hat H_0 =
\omega_0\hat a_1^\dagger\hat a_1
+\omega_0\hat a_2^\dagger\hat a_2
+\Omega\hat a_3^\dagger\hat a_3 .
\label{eq:H0}
\end{equation}
We describe the interactions between the resonators through the bilinear quadrature-coupling Hamiltonian
\begin{equation}
\begin{aligned}
\hat V={}&
J(\hat a_1+\hat a_1^\dagger)
 (\hat a_2+\hat a_2^\dagger)\\
&+\alpha\sum_{j=1,2}
(\hat a_j+\hat a_j^\dagger)
(\hat a_3+\hat a_3^\dagger).
\end{aligned}
\label{eq:V}
\end{equation}
Here, $J$ denotes the direct coupling between the two storage resonators, while $\alpha$ characterizes their symmetric coupling to the central pseudomode. Eq.~(\ref{eq:V}) represents an effective bilinear interaction. Its microscopic realization, including any additional terms required by a particular circuit- or dipole-coupled implementation, depends on the physical platform  \cite{kozin2024quantum,PhysRevLett.102.173602,parra2018quantum}.

In the weak-coupling regime, the counter-rotating terms oscillate at frequencies of the order of $2\omega_0$ or $\omega_0+\Omega$ in the interaction picture, whereas the excitation-conserving terms oscillate at the frequency difference $\omega_0-\Omega$. When the coupling strengths and relevant damping rates are sufficiently small compared with the bare mode frequencies, and the frequency shifts induced by the neglected terms are negligible on the timescale of interest, the rotating-wave approximation (RWA) can be applied. We therefore neglect the counter-rotating terms and obtain
\cite{1443594}
\begin{equation}
\begin{aligned}
\hat H_{\rm sys}={}&
\omega_0(\hat a_1^\dagger\hat a_1+
          \hat a_2^\dagger\hat a_2)
+\Omega\hat a_3^\dagger\hat a_3\\
&+J(\hat a_1^\dagger\hat a_2+
     \hat a_2^\dagger\hat a_1)\\
&+\alpha\sum_{j=1,2}
(\hat a_j^\dagger\hat a_3+
 \hat a_3^\dagger\hat a_j).
\end{aligned}
\label{eq:Hsys}
\end{equation}

The RWA Hamiltonian conserves the total excitation number
\begin{equation}
\hat N=
\hat a_1^\dagger\hat a_1+
\hat a_2^\dagger\hat a_2+
\hat a_3^\dagger\hat a_3,
\label{eq:Nhat}
\end{equation}
such that
\begin{equation}
[\hat H_{\rm sys},\hat N]=0.
\label{eq:comm_N}
\end{equation}
This conservation law applies to the isolated Hamiltonian dynamics. Once the pseudomode is coupled to the dissipative reservoir, the system excitation number is no longer conserved. Nevertheless, for an initial state in the single-excitation sector, the no-jump Hamiltonian evolution remains within the three-dimensional subspace spanned by
\begin{equation}
\{|1\rangle,|2\rangle,|3\rangle\}
=
\{\hat a_1^\dagger|0\rangle,
  \hat a_2^\dagger|0\rangle,
  \hat a_3^\dagger|0\rangle\},
\label{eq:basis}
\end{equation}
where $|0\rangle=|0,0,0\rangle$ denotes the joint vacuum. At zero temperature, a quantum jump associated with pseudomode loss transfers the system from this single-excitation sector to the vacuum.

To describe the irreversible loss of pseudomode excitations, we adopt the zero-temperature Lindblad master equation with the jump operator $\hat L=\sqrt{\gamma}\hat a_3$:
\begin{equation}
\begin{aligned}
\dot{\hat\rho}={}&
-i[\hat H_{\rm sys},\hat\rho]\\
&+\gamma\left(
\hat a_3\hat\rho\hat a_3^\dagger
-\frac12\{\hat a_3^\dagger\hat a_3,\hat\rho\}
\right).
\end{aligned}
\label{eq:master}
\end{equation}
The corresponding non-Hermitian Hamiltonian governing the unnormalized no-jump evolution is
\cite{PhysRevLett.134.180401}
\begin{equation}
\hat H_{\rm nh}=
\hat H_{\rm sys}
-\frac{i\gamma}{2}\hat a_3^\dagger\hat a_3.
\label{eq:Hnh}
\end{equation}
The imaginary term in Eq.~(\ref{eq:Hnh}) arises from the no-jump contribution of the specified Lindblad channel.

In the single-excitation basis $\{|1\rangle,|2\rangle,|3\rangle\}$, the matrix representation of Eq.~(\ref{eq:Hnh}) reads
\begin{equation}
H_{\rm nh}^{(3\times3)}=
\begin{pmatrix}
\omega_0 & J & \alpha\\
J & \omega_0 & \alpha\\
\alpha & \alpha & \Omega-i\gamma/2
\end{pmatrix}.
\label{eq:Heff33}
\end{equation} 

For a pure initial state in this sector, let $|\widetilde\psi(t)\rangle$ denote the unnormalized state
generated by $H_{\rm nh}^{(3\times3)}$. Under the assumptions of zero-temperature amplitude damping, no additional
dissipative channels, and the fact that every jump transfers the system to the vacuum, the unconditional density operator
can be written as
\begin{equation}
\begin{aligned}
\hat\rho(t)={}&
|\widetilde\psi(t)\rangle
\langle\widetilde\psi(t)|\\
&+\left[1-
\langle\widetilde\psi(t)|
\widetilde\psi(t)\rangle\right]
|0\rangle\langle0|.
\end{aligned}
\label{eq:rho_uncond}
\end{equation}
This expression follows because the vacuum is an absorbing state under the assumed zero-temperature dynamics.  

The effective Hamiltonian in Eq.~(\ref{eq:Heff33}) is invariant under the exchange of the two storage cells. Exploiting this
$\mathbb Z_2$ permutation symmetry \cite{10.1021/acs.jctc.5c01457}, we introduce the bright and dark states
\begin{equation}
|B\rangle=\frac{|1\rangle+|2\rangle}{\sqrt2},
\qquad
|D\rangle=\frac{|1\rangle-|2\rangle}{\sqrt2}.
\label{eq:BDstates}
\end{equation}
The corresponding orthogonal transformation is
\begin{equation}
U=
\begin{pmatrix}
1/\sqrt2&1/\sqrt2&0\\
1/\sqrt2&-1/\sqrt2&0\\
0&0&1
\end{pmatrix},
\qquad U^{-1}=U^T.
\label{eq:Umatrix}
\end{equation}
Transforming the effective Hamiltonian gives
\begin{equation}
\begin{aligned}
\widetilde H_{\rm nh}
&=UH_{\rm nh}^{(3\times3)}U^T\\
&=
\begin{pmatrix}
\omega_0+J&0&\sqrt2\alpha\\
0&\omega_0-J&0\\
\sqrt2\alpha&0&\Omega-i\gamma/2
\end{pmatrix}.
\end{aligned}
\label{eq:Htilde}
\end{equation}

The dark state has energy
\begin{equation}
\omega_D=\omega_0-J
\end{equation}
and is decoupled from the pseudomode because the two coupling
amplitudes cancel:
\begin{equation}
\langle 3|\hat{H}_{\rm nh}|D\rangle=\frac{\alpha-\alpha}{\sqrt{2}}=0.
\label{eq:dark_coupling}
\end{equation}

In contrast, the bright state has energy
\begin{equation}
\omega_B=\omega_0+J
\end{equation}
and couples to the pseudomode with the enhanced coupling
strength $g=\sqrt2\alpha$:
\begin{equation}
\langle3|\hat H_{\rm nh}|B\rangle
=\frac{\alpha+\alpha}{\sqrt2}
=\sqrt2\alpha.
\label{eq:bright_coupling}
\end{equation}
The dark state is decoupled from the pseudomode through the exchange symmetry of the two storage cells.

Eq.~(\ref{eq:Htilde}) separates the single-excitation manifold into a one-dimensional dark subspace and a
two-dimensional bright--pseudomode subspace. The following analysis focuses on the latter, either for initial states
without a dark-state component or when the bright sector is considered separately. In the basis $\{|B\rangle,|3\rangle\}$,
the reduced non-Hermitian Hamiltonian is
\begin{equation}
H_B=
\begin{pmatrix}
\omega_B&\sqrt2\alpha\\
\sqrt2\alpha&\Omega-i\gamma/2
\end{pmatrix}.
\label{eq:HB}
\end{equation}

The complex eigenvalues follow from
$\det(H_B-\nu I)=0$:
\begin{equation}
\begin{aligned}
\nu_\pm={}&
\frac{\omega_B+\Omega-i\gamma/2}{2}\\
&\pm
\sqrt{
\left(\frac{\omega_B-\Omega+i\gamma/2}{2}\right)^2
+2\alpha^2
}.
\end{aligned}
\label{eq:nu_pm}
\end{equation}
We first consider resonance between the bright mode and the pseudomode,
\begin{equation}
\omega_B=\omega_0+J=\Omega.
\label{eq:resonance}
\end{equation}
Under this condition, the eigenvalues become
\begin{equation}
\nu_\pm=
\Omega-i\frac{\gamma}{4}
\pm\sqrt{2\alpha^2-\frac{\gamma^2}{16}}.
\label{eq:nu_res}
\end{equation}

A second-order exceptional point (EP2) occurs when the discriminant vanishes and both eigenvalues and their
corresponding eigenvectors coalesce:
\begin{equation}
2\alpha^2-\frac{\gamma_{\rm EP}^2}{16}=0.
\end{equation}
The resulting critical dissipation rate is
\begin{equation}
\gamma_{\rm EP}=4\sqrt2|\alpha|.
\label{eq:gammaEP}
\end{equation}
The absolute value emphasizes that the EP threshold depends on the magnitude of the coupling strength. Without loss of
generality, the coupling $\alpha$ is taken to be real.

For $\gamma<\gamma_{\rm EP}$, the square-root term in Eq.~(\ref{eq:nu_res}) is real. The two eigenmodes have
different oscillation frequencies but share the same amplitude-decay rate $\gamma/4$. For $\gamma>\gamma_{\rm EP}$,
the square-root term becomes purely imaginary, and the real parts of the eigenvalues coincide at $\Omega$. Defining
\begin{equation}
\kappa=
\sqrt{\frac{\gamma^2}{16}-2\alpha^2},
\label{eq:kappa}
\end{equation}
the two amplitude-decay rates are
\begin{equation}
\Gamma_{\rm slow}=\frac{\gamma}{4}-\kappa,
\qquad
\Gamma_{\rm fast}=\frac{\gamma}{4}+\kappa.
\label{eq:Gamma}
\end{equation}
For $\alpha\neq0$, both rates are positive. Thus, beyond the EP2, the bright--pseudomode subsystem supports distinct
slow- and fast-decaying modes. 

For an initial bright state $|\psi(0)\rangle=c_0|B\rangle$, with $|c_0|=1$, the no-jump amplitudes in the supercritical regime
$\gamma>\gamma_{\rm EP}$ are
\begin{equation}
\begin{aligned}
c_B(t)=c_0e^{-i\Omega t}
\big[
&A_{\rm slow}e^{-\Gamma_{\rm slow}t}\\
+&A_{\rm fast}e^{-\Gamma_{\rm fast}t}
\big],
\end{aligned}
\label{eq:cB}
\end{equation}
and
\begin{equation}
c_3(t)=
-i c_0\frac{\sqrt2\alpha}{\kappa}
e^{-i\Omega t}
e^{-\gamma t/4}\sinh(\kappa t),
\label{eq:c3}
\end{equation}
where
\begin{equation}
A_{\rm slow}=
\frac12\left(1+\frac{\gamma}{4\kappa}\right),
\qquad
A_{\rm fast}=
\frac12\left(1-\frac{\gamma}{4\kappa}\right).
\label{eq:Acoeff}
\end{equation}
These expressions satisfy $c_B(0)=c_0$ and $c_3(0)=0$. They describe the unnormalized no-jump state. At the EP2,
the expressions containing $1/\kappa$ must be evaluated by taking their continuous limit. The resulting dynamics
contains a polynomial prefactor proportional to $t e^{-\gamma_{\rm EP}t/4}$. 

Under the assumptions leading to Eq.~(\ref{eq:rho_uncond}), the trace distance between the unconditional state and
the joint vacuum state is
\begin{equation}
\begin{aligned}
D(\rho(t),|0\rangle\langle0|)
&=\frac12
\left\|\rho(t)-|0\rangle\langle0|\right\|_1\\
&=\|\widetilde\psi(t)\|^2.
\end{aligned}
\label{eq:trace_dist_general}
\end{equation}
For the initial bright state considered above, the dark-state amplitude vanishes, and therefore
\begin{equation}
D(t)=|c_B(t)|^2+|c_3(t)|^2.
\label{eq:trace_dist}
\end{equation}

For bright-sector initial states, the trace distance is given by Eq.~(\ref{eq:trace_dist}), with no contribution from the
decoupled dark mode.

The Hamiltonian of the two storage resonators, which constitute the battery, is
\begin{equation}
\begin{aligned}
\hat H_{\rm QB}={}&
\omega_0(\hat a_1^\dagger\hat a_1+
          \hat a_2^\dagger\hat a_2)\\
&+J(\hat a_1^\dagger\hat a_2+
     \hat a_2^\dagger\hat a_1).
\end{aligned}
\label{eq:HQB}
\end{equation}
Within the single-excitation sector, its eigenstates are the bright and dark states, with energies
$\omega_B=\omega_0+J$ and $\omega_D=\omega_0-J$, respectively. We assume $\omega_0>|J|$, such that
the vacuum is the ground state of the battery Hamiltonian.

For the initial bright-state preparation and zero-temperature pseudomode damping considered above, tracing out the
pseudomode yields
\begin{equation}
\begin{aligned}
\hat\rho_{\rm QB}(t)
={}&[1-p(t)]|0_{\rm QB}\rangle\langle0_{\rm QB}|\\
&+p(t)|B\rangle\langle B|,
\qquad p(t)=|c_B(t)|^2.
\end{aligned}
\label{eq:rhoQB}
\end{equation}
Here, the battery vacuum population includes both the population transferred to the pseudomode and the population
lost through quantum jumps. The remaining bright-state population is $p(t)$.

The battery energy is
\begin{equation}
E_{\rm QB}(t)=
\operatorname{Tr}[\hat\rho_{\rm QB}(t)\hat H_{\rm QB}]
=\omega_Bp(t).
\label{eq:E_QB}
\end{equation}
To quantify the extractable work, we use the ergotropy
\begin{equation}
\mathcal E(t)=
\operatorname{Tr}[\hat\rho_{\rm QB}(t)\hat H_{\rm QB}]
-
\operatorname{Tr}[\hat\rho_{\rm QB}^{\rm pas}(t)
\hat H_{\rm QB}],
\label{eq:ergotropy_def}
\end{equation}
where $\hat\rho_{\rm QB}^{\rm pas}$ is the passive state obtained by assigning the largest eigenvalues of the
density operator to the lowest energy levels of the battery. The two nonzero eigenvalues of Eq.~(\ref{eq:rhoQB}) are
$p(t)$ and $1-p(t)$. The lowest single-excitation energy of the full two-cell battery is
\begin{equation}
\epsilon_{\min}=
\min(\omega_B,\omega_D)=\omega_0-|J|.
\label{eq:emin}
\end{equation}
Consequently, the passive energy is $\epsilon_{\min}\min[p(t),1-p(t)]$, and the ergotropy
becomes
\begin{equation}
\mathcal E(t)=
\omega_Bp(t)
-\epsilon_{\min}\min[p(t),1-p(t)].
\label{eq:ergotropy}
\end{equation}

Here, the ergotropy is defined with respect to arbitrary cyclic unitary operations on the full two-cell battery Hilbert space.

The instantaneous battery-energy depletion rate is defined as
\begin{equation}
P_{\rm bat}(t)\equiv -\frac{dE_{\rm QB}(t)}{dt},
\qquad
E_{\rm QB}(t)=\omega_B p(t).
\label{eq:PEdef}
\end{equation}

Using the bright-mode amplitude equation
\begin{equation}
i\dot c_B(t)=
\omega_Bc_B(t)+\sqrt2\alpha c_3(t),
\label{eq:cb_equation}
\end{equation}
we obtain
\begin{equation}
\frac{d}{dt}|c_B(t)|^2
=-2\sqrt2\alpha
\operatorname{Im}[c_B(t)c_3^*(t)].
\label{eq:population_derivative}
\end{equation}
It follows that
\begin{equation}
P_{\rm bat}(t)=2\sqrt{2}\alpha\omega_B\,{\rm Im}\!\left[c_B(t)c_3^{*}(t)\right].
\label{eq:power}
\end{equation}

The sign convention is such that \(P_{\rm bat}(t)>0\) when the battery energy decreases. This quantity describes the
instantaneous energy-transfer rate out of the bright battery mode. It characterizes the instantaneous energy transfer
from the battery to the pseudomode.

If the discharge power is defined through the decrease of ergotropy rather than the decrease of battery energy,
the appropriate quantity is
\begin{equation}
P_{\rm ergo}(t)\equiv -\frac{d\mathcal{E}(t)}{dt}.
\label{eq:ergotropy_power_def}
\end{equation}

Defining \(P_p(t)=-\dot{p}(t)\), differentiation of Eq.~(36) gives
\begin{equation}
P_{\rm ergo}(t)=
\begin{cases}
(\omega_B-\epsilon_{\min})P_p(t), & p(t)<1/2,\\[4pt]
(\omega_B+\epsilon_{\min})P_p(t), & p(t)>1/2.
\end{cases}
\label{eq:ergotropy_power}
\end{equation}

At \(p(t)=1/2\), the passive-state ordering changes and the ergotropy is generally not differentiable; the corresponding one-sided derivatives should
therefore be used. Eqs.~(\ref{eq:power}) and (\ref{eq:ergotropy_power}) describe distinct operational quantities. The former is the instantaneous depletion rate of the battery
energy and characterizes coherent energy transfer from the bright battery mode to the pseudomode. The latter quantifies the rate at which extractable work is
lost from the reduced battery state. Neither quantity should, in general, be identified directly with the irreversible energy current entering the external reservoir.

An exceptional point and the associated fast- and slow-decay channels do not, by themselves, establish the existence of a conventional quantum Mpemba effect.
A conventional Mpemba crossover requires at least two distinct initial states evolving under the same dynamical map, with a specified initial ordering of
their distances from the target stationary state and a subsequent reversal of that ordering. In particular, if two initial states satisfy
\begin{equation}
D_A(0)>D_B(0),
\tag{43}
\end{equation}
a relaxation crossover requires
\begin{equation}
D_A(t)<D_B(t)
\tag{44}
\end{equation}
at a later time.

In the present linear amplitude-damping dynamics, two preparations that differ only by an overall population factor along the same bright-state trajectory have
proportional relaxation distances. Such a trivial rescaling cannot generate a relaxation crossover while preserving the initial ordering. In contrast, the
resonant and detuned battery configurations considered below correspond to physically distinct operating points with different spectral compositions and
energy-transfer pathways. Their relaxation crossover therefore does not represent a conventional QMPE, which is defined for different initial states evolving under
the same dynamical map.

Instead, the comparison realizes an operating-point-dependent, Mpemba-like energetic relaxation inversion: an initially more energetic resonant battery can
relax faster than a less energetic detuned battery because resonance enhances the bright-mode coupling to the dissipative pseudomode, while exceptional-point
criticality restructures the transient relaxation dynamics. This terminology will be used below to distinguish the present operating-point comparison from a
conventional quantum Mpemba protocol.
\section{Results and dynamical analysis } \label{sec:results}

To examine how non-Hermitian spectral structure regulates the energetic dynamics of the proposed quantum battery, we investigate the complex spectrum, relaxation
behavior, and battery observables across the exceptional-point transition. 
We first characterize the exceptional-point spectral transition
of the bright--pseudomode subsystem. We then compare a fully charged resonant battery with a less energetic detuned battery in order to identify
operating-point-dependent, Mpemba-like relaxation inversions. Finally, we analyze the corresponding ergotropy, battery-energy depletion rate, and detuning dependence.

\subsection{Non-Hermitian spectral transition and decay-rate bifurcation}

\begin{figure}[!htb]
  \centering
  \includegraphics[width=0.49\linewidth]{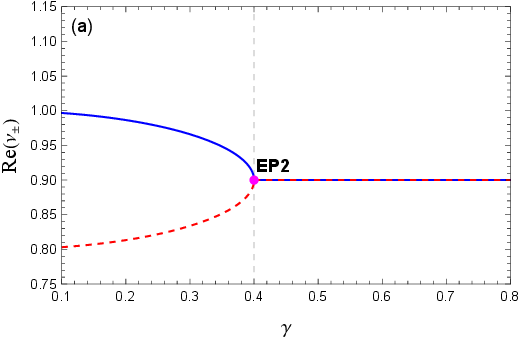}
  \includegraphics[width=0.49\linewidth]{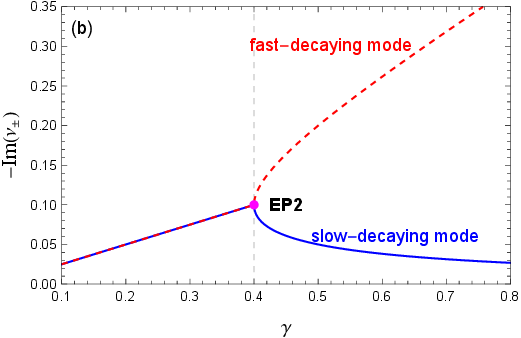}
  \caption{(a) Real parts of the complex eigenenergies $\mathrm{Re}(\nu)$ as a function of the dissipation rate $\gamma$. (b) Effective amplitude decay rates
  $-\mathrm{Im}(\nu)$, showing the bifurcation into fast- and slow-decaying modes beyond the EP2. The magenta marker denotes the EP2 at $\gamma_{\rm EP}=0.40$.
  Parameters: $\Omega=0.91$, $J=0.01$, $\omega_0=\Omega-J=0.90$, and $\alpha=\gamma_{\rm EP}/(4\sqrt{2})\simeq0.0707$. }\label{fig2}
\end{figure}

Fig.~\ref{fig2} shows the evolution of the complex eigenenergies of the effective bright--pseudomode Hamiltonian as the dissipation
rate is varied. The calculations are performed under the resonance condition $\omega_0+J=\Omega$, with $\Omega=0.91$, $J=0.01$, and
$\alpha=\gamma_{\rm EP}/(4\sqrt{2})\simeq0.0707$. For these parameters, the critical dissipation rate is
$\gamma_{\rm EP}=0.40$, corresponding to $\gamma_{\rm EP}/\Omega\simeq0.4396$.

As shown in Fig.~\ref{fig2}(a), the two eigenvalues have distinct real parts in the weak-dissipation regime. Their real-part splitting
decreases as $\gamma$ increases and vanishes at the EP2. Beyond this point, the real parts remain degenerate at the resonant
frequency. Thus, the spectral transition separates a regime with two distinct hybridized eigenfrequencies from one in which the
two eigenmodes have the same oscillation frequency.

The corresponding imaginary parts, plotted as effective amplitude decay rates in Fig.~\ref{fig2}(b), exhibit a complementary
behavior. Below the EP2, the two modes have the same decay rate, whereas above the EP2 their decay rates split into fast- and
slow-decaying branches. The fast-decaying branch becomes progressively more strongly damped as the dissipation increases.
By contrast, the decay rate of the slow branch grows more slowly and becomes increasingly separated from that of the fast branch.
This spectral bifurcation therefore introduces two distinct relaxation timescales into the bright--pseudomode subsystem.

At the EP2, the coalescence of the eigenvalues and eigenvectors produces a non-diagonalizable effective Hamiltonian. Consequently,
the corresponding time evolution contains a polynomial prefactor multiplying the exponential decay. This behavior distinguishes the exceptional-point dynamics from a simple exponential
relaxation governed by two independent eigenmodes. Taken together, the results in Fig.~\ref{fig2} establish the spectral basis for
the subsequent analysis: the EP2 marks the transition from equal-rate decay to a regime with distinct fast and slow
relaxation channels.

We emphasize that the two branches are referred to here as fast- and slow-decaying modes, respectively. Although their
decay rates become strongly different beyond the EP2, the slow-decaying mode remains coupled to the dissipative dynamics
and is not a strictly decoherence-free state. Accordingly, the spectral bifurcation alone does not establish a superradiant
or subradiant emission mechanism.

It is also important that increasing dissipation does not imply a monotonic acceleration of the long-time relaxation. In the strongly overdamped regime,
\[
\Gamma_{\rm slow}
=
\frac{\gamma}{4}
-
\sqrt{\frac{\gamma^2}{16}-2\alpha^2}
\simeq
\frac{2\alpha^2}{\gamma}
\qquad
(\gamma\gg\gamma_{\rm EP}),
\]
so that the slow branch becomes increasingly long lived as \(\gamma\) is further increased. The exceptional-point region therefore marks a crossover between
oscillatory energy exchange and a two-timescale overdamped relaxation regime, rather than a regime in which stronger pseudomode loss necessarily yields
faster long-time battery relaxation.

\subsection{Trace-distance dynamics and operating-point-dependent relaxation crossover} 

\begin{figure}[!htb]
  \centering
  \includegraphics[width=0.49\linewidth]{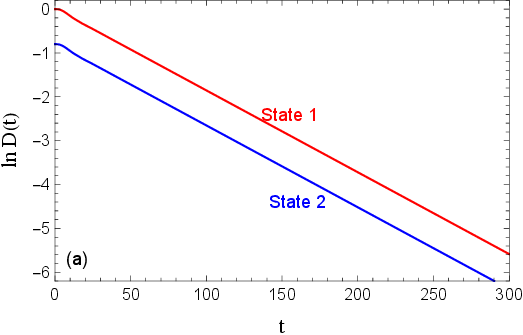}
  \includegraphics[width=0.49\linewidth]{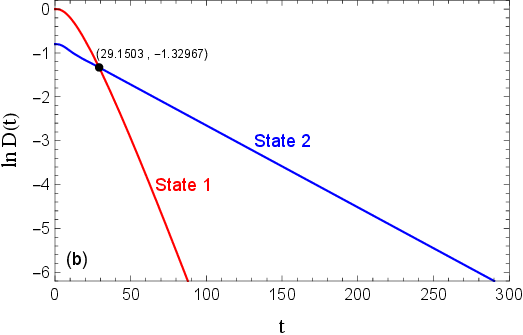}
  \caption{Time evolution of the logarithmic trace distance \(\ln D(t)\) as a function of scaled time for two bright-sector battery preparations at
\(\gamma=\gamma_{\rm EP}=0.40\). State 1 has bright-state weight \(|c_1|^2=1\), while State 2 has bright-state weight \(|c_2|^2=0.45^2=0.2025\), with the remaining population initially in the vacuum. (a) Reference configuration with \(\omega_{01}=\omega_{02}=1.1275\), for which the two trajectories differ only by an overall population factor and remain parallel in the logarithmic plot.
(b) Comparison of a fully charged resonant battery \((\omega_{01}=0.90)\) and an undercharged detuned battery
\((\omega_{02}=1.1275)\). The black dot marks the trace-distance crossover at
\(t=29.1503\). Panel (b) represents an operating-point-dependent, Mpemba-like
relaxation inversion rather than a conventional QMPE, because the two batteries
are governed by different system Hamiltonians and dynamical generators. Other
parameters are the same as in Fig.\ref{fig2}.}
  \label{fig3}
\end{figure}

We next examine whether resonance, detuning, and the critical spectral structure of the resonant active subsystem can reverse the relative relaxation ordering of
batteries prepared at different operating points.  Fig.~\ref{fig3} compares the time-dependent trace distances from the joint vacuum state for two bright-sector
preparations. The initial bright-state populations are specified by $|c_1|^2=1$ and $|c_2|^2=0.45^2=0.2025$, respectively. Thus, the second preparation has a smaller initial excitation
population and a correspondingly smaller initial trace distance. The amplitudes $c_1$ and $c_2$ characterize the weights of the bright component in the initial preparations; for $|c_2|<1$, the corresponding initial state includes a vacuum component rather than being a normalized pure one-excitation state.

Fig.~\ref{fig3}(a) provides a reference case in which both preparations have the same detuned storage-cell frequency,
$\omega_{01}=\omega_{02}=1.25\Omega-J=1.1275$. The two trajectories have the same dynamical parameters and
differ only in their initial bright-state populations. As a result, their trace distances retain the same time
dependence up to an overall population factor. In the logarithmic representation, this produces parallel relaxation curves,
with the initially more populated preparation remaining farther from the vacuum throughout the evolution. No relaxation
crossover occurs in this reference configuration.

A different behavior is obtained when the two preparations are assigned different operating frequencies, as shown in
Fig.~\ref{fig3}(b). State 1 is tuned to the bright-mode resonance, $\omega_{01}=\Omega-J=0.90$, whereas State 2 remains detuned,
with $\omega_{02}=1.1275$. At $\gamma=\gamma_{\rm EP}=0.40$, the resonant preparation experiences the enhanced relaxation associated with the
EP2 operating condition. The detuned preparation, in contrast, is weakly hybridized with the pseudomode because its bright-mode frequency is displaced from resonance. It therefore
exhibits slower pseudomode-mediated relaxation over the parameter range considered. The resulting trajectories cross at approximately $ t =29.1503$.
After this crossing, the trace distance of State 1 becomes smaller than that of State 2, despite its larger initial
excitation population.

This reversal shows that the relaxation behavior is not determined solely by the initial excitation population or stored energy. Instead, it is strongly
controlled by the spectral working point, namely the detuning between the bright battery mode and the pseudomode, together with the non-Hermitian critical
dynamics at the EP2. The resonant battery is initially more energetic, but its resonance-enhanced coupling to the lossy pseudomode enables faster excitation
transfer and faster approach to the vacuum. The detuned battery, by contrast, experiences suppressed hybridization with the pseudomode and therefore retains
its excitation for a longer time.

The crossing in Fig.~\ref{fig3}(b) thus realizes an operating-point-dependent, Mpemba-like energetic relaxation inversion: a battery initially farther from
the vacuum and carrying a larger stored energy relaxes faster than a less energetic battery. Since the two trajectories correspond to different storage
frequencies and hence different dynamical generators, this crossover is not a conventional quantum Mpemba effect. Rather, it demonstrates how resonance,
detuning, and exceptional-point criticality can be used to reverse the relative relaxation ordering of distinct battery operating points.
 
\subsection{Ergotropy retention and extractable-work crossover}

\begin{figure}[!htb]
  \centering
  \includegraphics[width=0.49\linewidth]{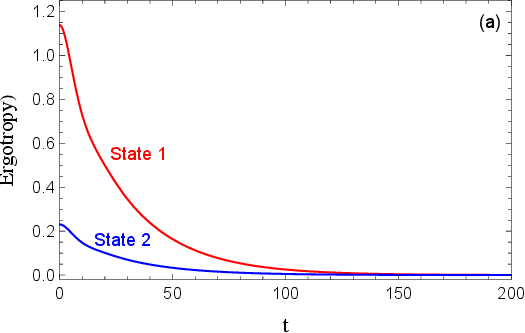}
  \includegraphics[width=0.49\linewidth]{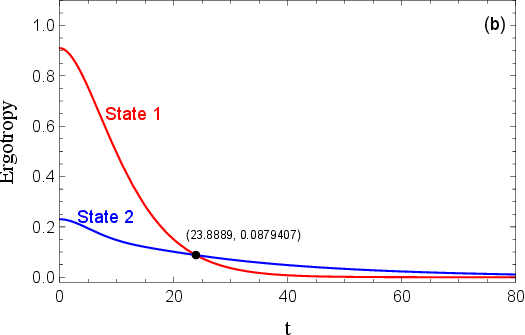}
  \caption{Time evolution of the battery ergotropy \(\mathcal{E}(t)\) for the two preparations considered in Fig.~3 at \(\gamma=\gamma_{\rm EP}=0.40\). (a) Reference configuration with \(\omega_{01}=\omega_{02}=1.1275\). (b) Comparison between the fully charged resonant battery \((\omega_{01}=0.90)\) and the undercharged detuned battery \((\omega_{02}=1.1275)\). The black dot marks the ergotropy crossover at \(t\simeq 23.9\). Other parameters are the same as in  Fig.\ref{fig2}.}
  \label{fig4}
\end{figure}

To determine whether the relaxation inversion is accompanied by a change in the extractable work stored in the battery,
we examine the time evolution of the battery ergotropy $\mathcal{E}(t)$ in Fig.~\ref{fig4}. Unlike the trace distance,
which characterizes the distinguishability of the full system state from the joint vacuum, ergotropy is evaluated
from the reduced density operator of the two storage resonators. It therefore quantifies the work extractable
from the battery under the unitary-operation convention specified in Sec.~\ref{sec:model}.

Fig.~\ref{fig4}(a) shows the reference case in which both initial preparations have the same detuned operating
frequency. Since the two preparations differ only in their initial bright-state populations, their subsequent
ergotropy dynamics are governed by the same relaxation profile, with different initial work contents. The initially
more populated preparation consequently retains the larger ergotropy over the evolution considered.

Fig.~\ref{fig4}(b) compares the fully charged resonant battery with the undercharged detuned battery. Because the two operating points have different battery Hamiltonians, the
comparison in Fig.~4(b) concerns the absolute extractable work of two differently tuned devices rather than the ergotropy ordering of two states of a single fixed
battery Hamiltonian. The resonant configuration initially possesses substantially larger extractable work, but its resonance-enhanced coupling to the dissipative pseudomode causes 
a more rapid loss of bright-mode population. The detuned battery, although initially less energetic and less charged, retains its extractable work for a longer time because off-resonant coupling suppresses
pseudomode-mediated energy transfer.

The ergotropy curves cross at \(t\simeq 23.9\), before the trace-distance crossover shown in Fig.~~\ref{fig3}(b). This difference demonstrates that the relaxation
of the full system state and the relaxation of extractable work are not equivalent. In particular, the passive-state contribution in Eq.~\eqref{eq:ergotropy} changes the relation between the bright-state population and ergotropy. The crossover therefore provides an energetic manifestation of the operating-point-dependent, Mpemba-like relaxation inversion: the initially more work-rich resonant battery
can lose its extractable work faster than the initially less work-rich detuned battery. Within this operational comparison, the crossing shows that the initially more work-rich resonant device can lose its extractable work faster than the less work-rich detuned device.
\subsection{Battery-energy depletion rate and transient energy transfer}

We further investigate the transient discharge dynamics through the battery-energy depletion rate \(P_{\rm bat}(t)=-dE_{\rm QB}(t)/dt\), as defined in Sec.~~\ref{sec:model}. This quantity
measures the instantaneous rate at which energy leaves the bright battery mode and is determined by the coherence-mediated energy current between the bright mode and the pseudomode. It should be distinguished from both the ergotropy-loss rate \(P_{\rm ergo}(t)\) and the irreversible energy current entering the external reservoir, since energy transferred to the pseudomode can in principle flow coherently back into the battery.

\begin{figure}[!htb]
  \centering
  \includegraphics[width=0.49\linewidth]{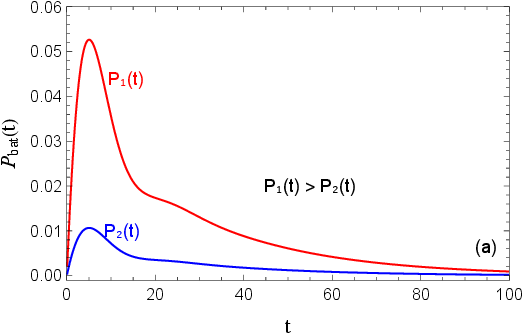}
  \includegraphics[width=0.49\linewidth]{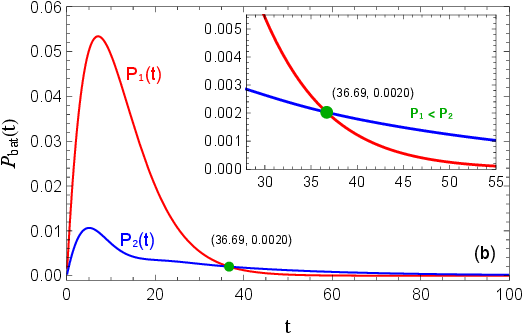}
 \caption{Time evolution of the battery-energy depletion rate \(P_{\rm bat}(t)=-dE_{\rm QB}(t)/dt\) for the two preparations considered in Fig.~3 at \(\gamma=\gamma_{\rm EP}=0.40\). (a) Reference configuration with
\(\omega_{01}=\omega_{02}=1.1275\). (b) Comparison between the resonant battery \((\omega_{01}=0.90)\) and the detuned battery \((\omega_{02}=1.1275)\). The inset enlarges the vicinity of the crossover, and
the green dot marks the depletion-rate crossing at \(t=36.69\). Other parameters are the same as in Fig.\ref{fig2}.}  \label{fig5}
\end{figure}

Fig.~\ref{fig5}(a) shows the reference case in which both initial preparations have the same detuned frequency.
The initially more populated battery has the larger energy-depletion rate over the time interval shown.
Both power curves decrease as the bright-state population is depleted, and no crossing is observed in this reference
configuration.

In Fig.~\ref{fig5}(b), the resonant State 1 exhibits a stronger early-time energy-transfer response, consistent
with its enhanced coupling to the pseudomode near the EP2 operating condition. Its power subsequently decreases
as the bright-state population is depleted. The detuned State 2 displays a slower time dependence over the
considered interval. The two power curves approach one another and exhibit a reported crossing at approximately
$ t=36.69$. Beyond this point, the instantaneous battery-energy depletion rate of State 2 exceeds that
of State 1. The late-time crossing of \(P_{\rm bat}(t)\) should not be interpreted as a reversal of the total released energy. It only indicates that, after the
resonant battery has undergone its earlier rapid depletion, the detuned battery can have the larger instantaneous battery-to-pseudomode transfer rate. 

\subsection{Detuning-controlled retention--release trade-off}

\begin{figure}[!htb]
  \centering
  \includegraphics[width=0.49\linewidth]{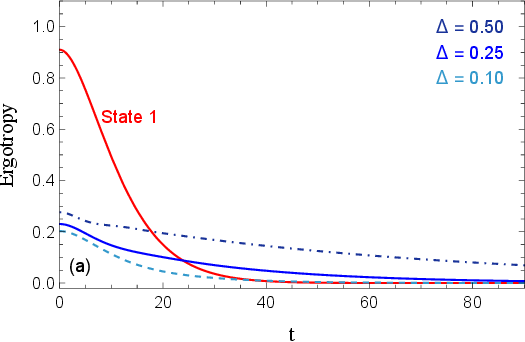}
  \includegraphics[width=0.49\linewidth]{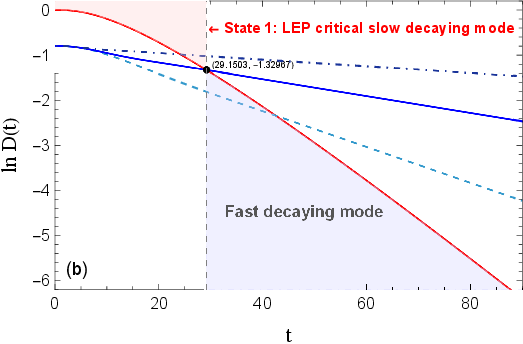}
  \caption{Time evolution of (a) the ergotropy and (b) the logarithmic trace distance $\ln D(t)$ as functions of the scaled time $ t$ at the dissipation rate $\gamma_{\text{EP}}=0.40$, comparing the resonant State 1 ($c_1=1.0$, $\omega_{01}=0.90$) with the off-resonant State 2 ($c_2=0.45$) at three bare-frequency settings: $\omega_{02}=0.991$, $1.1275$, and $1.355$ (labeled in the figure by $\Delta=0.10$, $0.25$, and $0.50$, respectively). Other parameters are the same to those in Fig.\ref{fig2}.}
  \label{fig6}
\end{figure}

Finally, we examine how the detuned operating point controls the trade-off between energy retention and energy release. We define the dimensional detuning
\(\delta=\omega_B-\Omega=\omega_0+J-\Omega,\) and the corresponding dimensionless detuning \( \Delta=\delta/\Omega. \)
Fig.~\ref{fig6} compares the resonant fully charged State 1 with an undercharged State 2 at three detuned storage frequencies, \(\omega_{02}=0.991\), \(1.1275\), and \(1.355\), corresponding to
\(\Delta=0.10\), \(0.25\), and \(0.50\), respectively. The pseudomode coupling and dissipation rate are kept fixed.

The trace-distance trajectories in Fig.~\ref{fig6}(b) show that moving the detuned battery farther away from resonance progressively changes its relaxation
timescale. This variation arises from the detuning dependence of the effective bright-mode--pseudomode hybridization. Near resonance, energy is transferred
efficiently to the dissipative pseudomode, whereas increasing detuning suppresses this transfer and prolongs excitation survival in the battery sector.

Fi.~\ref{fig6}(a) displays the corresponding evolution of the ergotropy. The detuning therefore acts as a direct control parameter for retained extractable work:
larger detuning generally favors longer ergotropy retention, while resonant operation favors rapid transient release. The comparison illustrates that the
exceptional point and detuning play complementary roles. The EP2 determines the critical spectral structure of the resonant active subsystem, whereas detuning
controls the degree to which the battery participates in pseudomode-mediated dissipation. Their interplay provides a practical route for selecting operating
points according to whether rapid discharge or prolonged energy retention is the desired task.

\section{CONCLUSIONS}

In summary, we have investigated the non-Hermitian spectral dynamics and energetic performance of a triangularly coupled open quantum battery consisting
of two storage resonators and a lossy pseudomode. Exploiting the exchange symmetry of the storage cells, we identified a decoupled dark mode and reduced
the active single-excitation dynamics to an effective bright--pseudomode two-mode system. Under resonance, this subsystem exhibits a second-order
exceptional point at \( \gamma_{\rm EP}=4\sqrt{2}|\alpha|,\) where the coalescence of eigenvalues and eigenvectors produces a Jordan-block
contribution to the time evolution.

Beyond the EP2, the spectrum separates into fast- and slow-decaying branches. This bifurcation generates two distinct relaxation timescales and shows that
stronger dissipation does not necessarily imply faster long-time discharge. Instead, the exceptional-point region separates oscillatory energy exchange
from an overdamped regime in which rapid transient depletion can coexist witha long-lived slow relaxation channel. 

We further analyzed the trace-distance survival probability, battery energy, ergotropy, and instantaneous battery-energy depletion rate. Comparing a fully
charged resonant battery with an undercharged detuned battery, we found that the resonant configuration can initially store more energy and extractable work
while nevertheless relaxing and discharging more rapidly. The detuned configuration suppresses pseudomode-mediated energy transfer and consequently
retains both excitation and ergotropy for a longer time. The resulting trace-distance, ergotropy, and depletion-rate crossovers reveal an
operating-point-dependent, Mpemba-like energetic relaxation inversion.

We emphasize that this inversion is not a conventional quantum Mpemba effect: the resonant and detuned batteries have different storage frequencies and hence
evolve under different Hamiltonians and dynamical generators. Rather, it is a spectrally controlled comparison between distinct battery operating points, in
which resonance and exceptional-point criticality favor rapid transient energy release, whereas detuning favors prolonged retention. These results establish
exceptional points and frequency detuning as complementary control parameters for balancing energy storage and on-demand release in open quantum batteries.
\section*{Author contributions}
S. C. Zhao conceived the idea. N. Y. Zhuang performed the numerical computations and wrote the draft, and S. C. Zhao did the analysis and revised the paper.

\section{Acknowledgment}

This work is supported by the National Natural Science Foundation of China ( Grant Nos. 62065009 and 61565008 ).

\section*{Data Availability Statement}

All data included in this manuscript are available upon reasonable request by contacting with the corresponding author.

\section*{Appendix A:}\label{A}
\subsection*{A.1. Effective $2\times 2$ Reduction}
The system possesses a $\mathbb{Z}_2$ permutation symmetry under the exchange $|1\rangle\leftrightarrow|2\rangle$. Accordingly, we introduce the orthonormal bright--dark basis
\begin{equation}
|B\rangle=\frac{|1\rangle+|2\rangle}{\sqrt{2}},
\quad
|D\rangle=\frac{|1\rangle-|2\rangle}{\sqrt{2}},
\quad
|3\rangle=|3\rangle .
\tag{A1}
\end{equation}
The corresponding unitary transformation is
\begin{equation}
U=
\begin{pmatrix}
1/\sqrt{2} & 1/\sqrt{2} & 0\\
1/\sqrt{2} & -1/\sqrt{2} & 0\\
0&0&1
\end{pmatrix},
\qquad U^\dagger U=I.
\tag{A2}
\end{equation}

Applying $\widetilde{H}_{\mathrm{eff}}=UH_{\mathrm{eff}}^{(3\times3)}U^\dagger$ to the effective Hamiltonian in the bare basis gives
\begin{equation}
\widetilde{H}_{\mathrm{eff}}=
\begin{pmatrix}
\omega_0+J & 0 & \sqrt{2}\alpha\\
0 & \omega_0-J & 0\\
\sqrt{2}\alpha & 0 & \Omega-i\gamma/2
\end{pmatrix}.
\tag{A3}
\end{equation}
Thus, the dark state $|D\rangle$ is decoupled from both the bright state and the pseudomode, with eigenenergy $\omega_D=\omega_0-J$. In contrast, the symmetric coupling enhances the bright--pseudomode interaction to $\sqrt{2}\alpha$. Consequently, the dynamics in the active subspace $\{|B\rangle,|3\rangle\}$ is governed by the effective non-Hermitian Hamiltonian
\begin{equation}
H_B=
\begin{pmatrix}
\omega_0+J & \sqrt{2}\alpha\\
\sqrt{2}\alpha & \Omega-i\gamma/2
\end{pmatrix}.
\tag{A4}
\end{equation}
The dark state is unaffected by the pseudomode-induced dissipation under the assumed exchange symmetry and single-channel damping. The $2\times2$ reduction therefore describes the bright-sector dynamics relevant to pseudomode-mediated energy exchange and dissipation.

\section*{Appendix B: }

\subsection*{B.1. Exact Propagator for Arbitrary Detuning}\label{B.1.}

The no-jump dynamics in the active single-excitation subspace
$\{|B\rangle,|3\rangle\}$ is governed by
\begin{equation}
H_B=
\begin{pmatrix}
\omega_0+J & \sqrt{2}\alpha\\
\sqrt{2}\alpha & \Omega-i\gamma/2
\end{pmatrix}.
\tag{B1}
\end{equation}
Its eigenvalues are
\begin{equation}
\nu_\pm=\bar{\nu}\pm\Delta,
\tag{B2}
\end{equation}
where
\begin{equation}\scriptsize
\bar{\nu}=\frac{\omega_0+J+\Omega-i\gamma/2}{2},
\quad
\Delta=
\sqrt{
\left(\frac{\omega_0+J-\Omega+i\gamma/2}{2}\right)^2
+2\alpha^2}.
\tag{B3}
\end{equation}

By the Cayley--Hamilton theorem, the propagator
$U(t)=e^{-iH_Bt}$ can be expressed as a linear combination of
$I$ and $H_B$. For $\Delta\neq0$, this gives
\begin{equation}
U(t)=e^{-i\bar{\nu}t}
\left[
\cos(\Delta t)I
-i\frac{\sin(\Delta t)}{\Delta}
(H_B-\bar{\nu}I)
\right].
\tag{B4}
\end{equation}
Explicitly,
\begin{equation}\scriptsize
U(t)=e^{-i\bar{\nu}t}
\begin{pmatrix}
\cos(\Delta t)-i\frac{\delta+i\gamma/2}{2\Delta}
\sin(\Delta t)
&
-i\frac{\sqrt{2}\alpha}{\Delta}\sin(\Delta t)
\\[2pt]
-i\frac{\sqrt{2}\alpha}{\Delta}\sin(\Delta t)
&
\cos(\Delta t)+i\frac{\delta+i\gamma/2}{2\Delta}
\sin(\Delta t)
\end{pmatrix},
\tag{B5}
\end{equation}
where $\delta=\omega_0+J-\Omega$ denotes the real-frequency
detuning. The expression at $\Delta=0$ is obtained by taking
the continuous limit of Eq.~(B4).

\subsection*{B.2. Resonant Evolution and Decay-Mode Decomposition}\label{B.2.}

Under the resonance condition $\omega_0+J=\Omega$,
\begin{equation}
\bar{\nu}=\Omega-i\frac{\gamma}{4},
\qquad
\Delta=\sqrt{2\alpha^2-\frac{\gamma^2}{16}}.
\tag{B6}
\end{equation}
The propagator becomes
\begin{equation}\scriptsize
U_{\mathrm{res}}(t)=
e^{-i\Omega t-\gamma t/4}
\begin{pmatrix}
\cos(\Delta t)+\dfrac{\gamma}{4\Delta}\sin(\Delta t)
&
-i\dfrac{\sqrt{2}\alpha}{\Delta}\sin(\Delta t)
\\[4pt]
-i\dfrac{\sqrt{2}\alpha}{\Delta}\sin(\Delta t)
&
\cos(\Delta t)-\dfrac{\gamma}{4\Delta}\sin(\Delta t)
\end{pmatrix}.
\tag{B7}
\end{equation}

For an initial bright state
$|\psi(0)\rangle=c_0|B\rangle$, the no-jump amplitudes are
\begin{equation}
\begin{pmatrix}
c_B(t)\\ c_3(t)
\end{pmatrix}
=
c_0e^{-i\Omega t-\gamma t/4}
\begin{pmatrix}
\cos(\Delta t)+\dfrac{\gamma}{4\Delta}\sin(\Delta t)
\\[4pt]
-i\dfrac{\sqrt{2}\alpha}{\Delta}\sin(\Delta t)
\end{pmatrix}.
\tag{B8}
\end{equation}

For $\gamma>\gamma_{\mathrm{EP}}=4\sqrt{2}|\alpha|$,
write $\Delta=i\kappa$, where
\begin{equation*}
\kappa=\sqrt{\frac{\gamma^2}{16}-2\alpha^2}.
\end{equation*}
The bright-state amplitude then separates into two decay
components:
\begin{equation}
c_B(t)=c_0e^{-i\Omega t}
\left[
A_{\mathrm{slow}}e^{-\Gamma_{\mathrm{slow}}t}
+
A_{\mathrm{fast}}e^{-\Gamma_{\mathrm{fast}}t}
\right],
\tag{B9}
\end{equation}
with
\begin{equation}
\begin{aligned}
\Gamma_{\mathrm{slow}}&=\frac{\gamma}{4}-\kappa,
&
A_{\mathrm{slow}}&=\frac12
\left(1+\frac{\gamma}{4\kappa}\right),\\
\Gamma_{\mathrm{fast}}&=\frac{\gamma}{4}+\kappa,
&
A_{\mathrm{fast}}&=\frac12
\left(1-\frac{\gamma}{4\kappa}\right).
\end{aligned}
\tag{B10}
\end{equation}
Here, $\Gamma_{\mathrm{slow}}$ and $\Gamma_{\mathrm{fast}}$
are the amplitude decay rates of the slow- and fast-decaying
modes, respectively.

\subsection*{B.3. Jordan Dynamics at the EP2}\label{B.3.}

At the second-order exceptional point (EP2),
$\gamma=\gamma_{\mathrm{EP}}=4\sqrt{2}\alpha$ for
$\alpha>0$, the eigenvalues and eigenvectors coalesce at
\begin{equation}
\nu_{\mathrm{EP}}=\Omega-i\frac{\gamma_{\mathrm{EP}}}{4},
\qquad
|u_1\rangle=\frac{1}{\sqrt{2}}
\begin{pmatrix}1\\-i\end{pmatrix}.
\tag{B11}
\end{equation}
The Hamiltonian is defective and admits a generalized
eigenvector satisfying
$(H_B-\nu_{\mathrm{EP}}I)|u_2\rangle=|u_1\rangle$:
\begin{equation}
|u_2\rangle=
\frac{1}{2\alpha}
\begin{pmatrix}-i\\0\end{pmatrix}.
\tag{B12}
\end{equation}
With $P=(|u_1\rangle,|u_2\rangle)$, the Jordan representation is
\begin{equation}
P^{-1}H_BP=
\begin{pmatrix}
\nu_{\mathrm{EP}}&1\\
0&\nu_{\mathrm{EP}}
\end{pmatrix}.
\tag{B13}
\end{equation}

Taking the limit $\Delta\rightarrow0$ in Eq.~(B7), the
propagator at the EP2 is
\begin{equation}
U_{\mathrm{EP}}(t)=
e^{-i\Omega t-\gamma_{\mathrm{EP}}t/4}
\begin{pmatrix}
1+\dfrac{\gamma_{\mathrm{EP}}t}{4}
&
-i\sqrt{2}\alpha t
\\
-i\sqrt{2}\alpha t
&
1-\dfrac{\gamma_{\mathrm{EP}}t}{4}
\end{pmatrix}.
\tag{B14}
\end{equation}
Consequently, for the initial state
$|\psi(0)\rangle=c_0|B\rangle$, the amplitudes evolve as
\begin{equation}
\begin{pmatrix}
c_B(t)\\c_3(t)
\end{pmatrix}
=
c_0e^{-i\Omega t-\sqrt{2}\alpha t}
\begin{pmatrix}
1+\sqrt{2}\alpha t\\
-i\sqrt{2}\alpha t
\end{pmatrix}.
\tag{B15}
\end{equation}
The linear-in-time prefactors arise from the nilpotent part
of the Jordan block and modify the exponential decay at the EP2.

\section*{Appendix C }

\subsection*{C.1. Trace Distance from the No-Jump State}\label{C.1.}

For an initial state in the active single-excitation subspace,
the zero-temperature pseudomode damping gives the unconditional
state
\begin{equation}
\rho(t)=|\psi(t)\rangle\langle\psi(t)|
+\left[1-\|\psi(t)\|^2\right]|0\rangle\langle0|,
\tag{C1}
\end{equation}
where
$|\psi(t)\rangle=c_B(t)|B\rangle+c_3(t)|3\rangle$
is the unnormalized no-jump state and
$\|\psi(t)\|^2=|c_B(t)|^2+|c_3(t)|^2$.
In the basis $\{|B\rangle,|3\rangle,|0\rangle\}$,
the difference from the reference vacuum state is
\begin{equation}
\rho(t)-|0\rangle\langle0|=
\begin{pmatrix}
|c_B|^2 & c_Bc_3^* & 0\\
c_3c_B^* & |c_3|^2 & 0\\
0&0&-\|\psi\|^2
\end{pmatrix}.
\tag{C2}
\end{equation}
Its eigenvalues are $\{\|\psi\|^2,-\|\psi\|^2,0\}$.
Consequently, the trace distance is exactly
\begin{equation}
D(t)=\frac12\operatorname{Tr}
\left|\rho(t)-|0\rangle\langle0|\right|
=\|\psi(t)\|^2
=|c_B(t)|^2+|c_3(t)|^2.
\tag{C3}
\end{equation}
Thus, the trace distance to the vacuum is equal to the
no-jump survival probability in the active subspace.

\subsection*{C.2. Microscopic Discharging Power}\label{C.2.}

Tracing out the pseudomode, the mean energy of the two-cell
battery is
\begin{equation}
E_{\mathrm{QB}}(t)=\omega_B|c_B(t)|^2,
\qquad \omega_B=\omega_0+J.
\tag{C4}
\end{equation}
The corresponding energy-depletion rate is defined as
\begin{equation}
P_E(t)=-\frac{dE_{\mathrm{QB}}(t)}{dt}.
\tag{C5}
\end{equation}
From the effective Schr\"odinger equation,
\begin{equation*}
\dot c_B(t)=-i\omega_Bc_B(t)-i\sqrt{2}\alpha c_3(t),
\end{equation*}
we obtain
\begin{equation*}
\frac{d|c_B(t)|^2}{dt}
=-2\sqrt{2}\alpha\,
\operatorname{Im}[c_B(t)c_3^*(t)].
\end{equation*}
Substitution into Eq.~(C5) yields
\begin{equation}
P_E(t)=2\sqrt{2}\alpha\omega_B
\operatorname{Im}[c_B(t)c_3^*(t)].
\tag{C6}
\end{equation}
This expression identifies the energy-depletion rate with
the coherence-mediated energy current between the bright
battery mode and the pseudomode. It describes their
instantaneous energy transfer and may become negative when
energy flows back into the battery.

\bibliography{references}

\begin{thebibliography}{40}%
\makeatletter
\providecommand \@ifxundefined [1]{%
 \@ifx{#1\undefined}
}%
\providecommand \@ifnum [1]{%
 \ifnum #1\expandafter \@firstoftwo
 \else \expandafter \@secondoftwo
 \fi
}%
\providecommand \@ifx [1]{%
 \ifx #1\expandafter \@firstoftwo
 \else \expandafter \@secondoftwo
 \fi
}%
\providecommand \natexlab [1]{#1}%
\providecommand \enquote  [1]{``#1''}%
\providecommand \bibnamefont  [1]{#1}%
\providecommand \bibfnamefont [1]{#1}%
\providecommand \citenamefont [1]{#1}%
\providecommand \href@noop [0]{\@secondoftwo}%
\providecommand \href [0]{\begingroup \@sanitize@url \@href}%
\providecommand \@href[1]{\@@startlink{#1}\@@href}%
\providecommand \@@href[1]{\endgroup#1\@@endlink}%
\providecommand \@sanitize@url [0]{\catcode `\\12\catcode `\$12\catcode
  `\&12\catcode `\#12\catcode `\^12\catcode `\_12\catcode `\%12\relax}%
\providecommand \@@startlink[1]{}%
\providecommand \@@endlink[0]{}%
\providecommand \url  [0]{\begingroup\@sanitize@url \@url }%
\providecommand \@url [1]{\endgroup\@href {#1}{\urlprefix }}%
\providecommand \urlprefix  [0]{URL }%
\providecommand \Eprint [0]{\href }%
\providecommand \doibase [0]{https://doi.org/}%
\providecommand \selectlanguage [0]{\@gobble}%
\providecommand \bibinfo  [0]{\@secondoftwo}%
\providecommand \bibfield  [0]{\@secondoftwo}%
\providecommand \translation [1]{[#1]}%
\providecommand \BibitemOpen [0]{}%
\providecommand \bibitemStop [0]{}%
\providecommand \bibitemNoStop [0]{.\EOS\space}%
\providecommand \EOS [0]{\spacefactor3000\relax}%
\providecommand \BibitemShut  [1]{\csname bibitem#1\endcsname}%
\let\auto@bib@innerbib\@empty
\bibitem [{\citenamefont {Andolina}\ \emph {et~al.}(2019)\citenamefont
  {Andolina}, \citenamefont {Keck}, \citenamefont {Mari}, \citenamefont
  {Campisi}, \citenamefont {Giovannetti},\ and\ \citenamefont
  {Polini}}]{PhysRevLett.122.047702}%
  \BibitemOpen
  \bibfield  {author} {\bibinfo {author} {\bibfnamefont {G.~M.}\ \bibnamefont
  {Andolina}}, \bibinfo {author} {\bibfnamefont {M.}~\bibnamefont {Keck}},
  \bibinfo {author} {\bibfnamefont {A.}~\bibnamefont {Mari}}, \bibinfo {author}
  {\bibfnamefont {M.}~\bibnamefont {Campisi}}, \bibinfo {author} {\bibfnamefont
  {V.}~\bibnamefont {Giovannetti}},\ and\ \bibinfo {author} {\bibfnamefont
  {M.}~\bibnamefont {Polini}},\ }\href
  {https://doi.org/10.1103/PhysRevLett.122.047702} {\bibfield  {journal}
  {\bibinfo  {journal} {Phys. Rev. Lett.}\ }\textbf {\bibinfo {volume} {122}},\
  \bibinfo {pages} {047702} (\bibinfo {year} {2019})}\BibitemShut {NoStop}%
\bibitem [{\citenamefont {Shi}\ \emph {et~al.}(2022)\citenamefont {Shi},
  \citenamefont {Ding}, \citenamefont {Wan}, \citenamefont {Wang},\ and\
  \citenamefont {Yang}}]{PhysRevLett.129.130602}%
  \BibitemOpen
  \bibfield  {author} {\bibinfo {author} {\bibfnamefont {H.-L.}\ \bibnamefont
  {Shi}}, \bibinfo {author} {\bibfnamefont {S.}~\bibnamefont {Ding}}, \bibinfo
  {author} {\bibfnamefont {Q.-K.}\ \bibnamefont {Wan}}, \bibinfo {author}
  {\bibfnamefont {X.-H.}\ \bibnamefont {Wang}},\ and\ \bibinfo {author}
  {\bibfnamefont {W.-L.}\ \bibnamefont {Yang}},\ }\href
  {https://doi.org/10.1103/PhysRevLett.129.130602} {\bibfield  {journal}
  {\bibinfo  {journal} {Phys. Rev. Lett.}\ }\textbf {\bibinfo {volume} {129}},\
  \bibinfo {pages} {130602} (\bibinfo {year} {2022})}\BibitemShut {NoStop}%
\bibitem [{\citenamefont {Campaioli}\ \emph {et~al.}(2024)\citenamefont
  {Campaioli}, \citenamefont {Gherardini}, \citenamefont {Quach}, \citenamefont
  {Polini},\ and\ \citenamefont {Andolina}}]{RevModPhys.96.031001}%
  \BibitemOpen
  \bibfield  {author} {\bibinfo {author} {\bibfnamefont {F.}~\bibnamefont
  {Campaioli}}, \bibinfo {author} {\bibfnamefont {S.}~\bibnamefont
  {Gherardini}}, \bibinfo {author} {\bibfnamefont {J.~Q.}\ \bibnamefont
  {Quach}}, \bibinfo {author} {\bibfnamefont {M.}~\bibnamefont {Polini}},\ and\
  \bibinfo {author} {\bibfnamefont {G.~M.}\ \bibnamefont {Andolina}},\ }\href
  {https://doi.org/10.1103/RevModPhys.96.031001} {\bibfield  {journal}
  {\bibinfo  {journal} {Rev. Mod. Phys.}\ }\textbf {\bibinfo {volume} {96}},\
  \bibinfo {pages} {031001} (\bibinfo {year} {2024})}\BibitemShut {NoStop}%
\bibitem [{\citenamefont {Song}\ \emph
  {et~al.}(2026{\natexlab{a}})\citenamefont {Song}, \citenamefont {Cao},
  \citenamefont {Song}, \citenamefont {Ye},\ and\ \citenamefont
  {Wang}}]{rkyk-14dj}%
  \BibitemOpen
  \bibfield  {author} {\bibinfo {author} {\bibfnamefont {M.-L.}\ \bibnamefont
  {Song}}, \bibinfo {author} {\bibfnamefont {Z.}~\bibnamefont {Cao}}, \bibinfo
  {author} {\bibfnamefont {X.-K.}\ \bibnamefont {Song}}, \bibinfo {author}
  {\bibfnamefont {L.}~\bibnamefont {Ye}},\ and\ \bibinfo {author}
  {\bibfnamefont {D.}~\bibnamefont {Wang}},\ }\href
  {https://doi.org/10.1103/rkyk-14dj} {\bibfield  {journal} {\bibinfo
  {journal} {Phys. Rev. A}\ }\textbf {\bibinfo {volume} {113}},\ \bibinfo
  {pages} {022209} (\bibinfo {year} {2026}{\natexlab{a}})}\BibitemShut
  {NoStop}%
\bibitem [{\citenamefont {Cenedese}\ \emph {et~al.}(2026)\citenamefont
  {Cenedese}, \citenamefont {Benenti}, \citenamefont {Ferraro},\ and\
  \citenamefont {Genoni}}]{f591-hx6x}%
  \BibitemOpen
  \bibfield  {author} {\bibinfo {author} {\bibfnamefont {G.}~\bibnamefont
  {Cenedese}}, \bibinfo {author} {\bibfnamefont {G.}~\bibnamefont {Benenti}},
  \bibinfo {author} {\bibfnamefont {D.}~\bibnamefont {Ferraro}},\ and\ \bibinfo
  {author} {\bibfnamefont {M.~G.}\ \bibnamefont {Genoni}},\ }\href
  {https://doi.org/10.1103/f591-hx6x} {\bibfield  {journal} {\bibinfo
  {journal} {Phys. Rev. Lett.}\ }\textbf {\bibinfo {volume} {137}},\ \bibinfo
  {pages} {050406} (\bibinfo {year} {2026})}\BibitemShut {NoStop}%
\bibitem [{\citenamefont {Jiang}\ \emph {et~al.}(2026)\citenamefont {Jiang},
  \citenamefont {Cao}, \citenamefont {Zhang}, \citenamefont {Song},\ and\
  \citenamefont {Wang}}]{hfrl-kwcd}%
  \BibitemOpen
  \bibfield  {author} {\bibinfo {author} {\bibfnamefont {J.-J.}\ \bibnamefont
  {Jiang}}, \bibinfo {author} {\bibfnamefont {J.-D.}\ \bibnamefont {Cao}},
  \bibinfo {author} {\bibfnamefont {Y.-F.}\ \bibnamefont {Zhang}}, \bibinfo
  {author} {\bibfnamefont {M.-L.}\ \bibnamefont {Song}},\ and\ \bibinfo
  {author} {\bibfnamefont {D.}~\bibnamefont {Wang}},\ }\href
  {https://doi.org/10.1103/hfrl-kwcd} {\bibfield  {journal} {\bibinfo
  {journal} {Phys. Rev. A}\ }\textbf {\bibinfo {volume} {114}},\ \bibinfo
  {pages} {022420} (\bibinfo {year} {2026})}\BibitemShut {NoStop}%
\bibitem [{\citenamefont {Pokhrel}\ and\ \citenamefont
  {Gea-Banacloche}(2025)}]{PhysRevLett.134.130401}%
  \BibitemOpen
  \bibfield  {author} {\bibinfo {author} {\bibfnamefont {S.}~\bibnamefont
  {Pokhrel}}\ and\ \bibinfo {author} {\bibfnamefont {J.}~\bibnamefont
  {Gea-Banacloche}},\ }\href {https://doi.org/10.1103/PhysRevLett.134.130401}
  {\bibfield  {journal} {\bibinfo  {journal} {Phys. Rev. Lett.}\ }\textbf
  {\bibinfo {volume} {134}},\ \bibinfo {pages} {130401} (\bibinfo {year}
  {2025})}\BibitemShut {NoStop}%
\bibitem [{\citenamefont {Yan}\ \emph {et~al.}(2026)\citenamefont {Yan},
  \citenamefont {Liu}, \citenamefont {Xiao}, \citenamefont {Lin}, \citenamefont
  {Song}, \citenamefont {Chen}, \citenamefont {Nori},\ and\ \citenamefont
  {Xia}}]{43n6-rnj3}%
  \BibitemOpen
  \bibfield  {author} {\bibinfo {author} {\bibfnamefont {K.-X.}\ \bibnamefont
  {Yan}}, \bibinfo {author} {\bibfnamefont {Y.}~\bibnamefont {Liu}}, \bibinfo
  {author} {\bibfnamefont {Y.}~\bibnamefont {Xiao}}, \bibinfo {author}
  {\bibfnamefont {J.-H.}\ \bibnamefont {Lin}}, \bibinfo {author} {\bibfnamefont
  {J.}~\bibnamefont {Song}}, \bibinfo {author} {\bibfnamefont {Y.-H.}\
  \bibnamefont {Chen}}, \bibinfo {author} {\bibfnamefont {F.}~\bibnamefont
  {Nori}},\ and\ \bibinfo {author} {\bibfnamefont {Y.}~\bibnamefont {Xia}},\
  }\href {https://doi.org/10.1103/43n6-rnj3} {\bibfield  {journal} {\bibinfo
  {journal} {Phys. Rev. Lett.}\ }\textbf {\bibinfo {volume} {136}},\ \bibinfo
  {pages} {180401} (\bibinfo {year} {2026})}\BibitemShut {NoStop}%
\bibitem [{\citenamefont {Barra}(2019)}]{PhysRevLett.122.210601}%
  \BibitemOpen
  \bibfield  {author} {\bibinfo {author} {\bibfnamefont {F.}~\bibnamefont
  {Barra}},\ }\href {https://doi.org/10.1103/PhysRevLett.122.210601} {\bibfield
   {journal} {\bibinfo  {journal} {Phys. Rev. Lett.}\ }\textbf {\bibinfo
  {volume} {122}},\ \bibinfo {pages} {210601} (\bibinfo {year}
  {2019})}\BibitemShut {NoStop}%
\bibitem [{\citenamefont {Ahmadi}\ \emph {et~al.}(2024)\citenamefont {Ahmadi},
  \citenamefont {Mazurek}, \citenamefont {Horodecki},\ and\ \citenamefont
  {Barzanjeh}}]{PhysRevLett.132.210402}%
  \BibitemOpen
  \bibfield  {author} {\bibinfo {author} {\bibfnamefont {B.}~\bibnamefont
  {Ahmadi}}, \bibinfo {author} {\bibfnamefont {P.}~\bibnamefont {Mazurek}},
  \bibinfo {author} {\bibfnamefont {P.}~\bibnamefont {Horodecki}},\ and\
  \bibinfo {author} {\bibfnamefont {S.}~\bibnamefont {Barzanjeh}},\ }\href
  {https://doi.org/10.1103/PhysRevLett.132.210402} {\bibfield  {journal}
  {\bibinfo  {journal} {Phys. Rev. Lett.}\ }\textbf {\bibinfo {volume} {132}},\
  \bibinfo {pages} {210402} (\bibinfo {year} {2024})}\BibitemShut {NoStop}%
\bibitem [{\citenamefont {Medina}\ \emph {et~al.}(2025)\citenamefont {Medina},
  \citenamefont {Culhane}, \citenamefont {Binder}, \citenamefont {Landi},\ and\
  \citenamefont {Goold}}]{PhysRevLett.134.220402}%
  \BibitemOpen
  \bibfield  {author} {\bibinfo {author} {\bibfnamefont {I.}~\bibnamefont
  {Medina}}, \bibinfo {author} {\bibfnamefont {O.}~\bibnamefont {Culhane}},
  \bibinfo {author} {\bibfnamefont {F.~C.}\ \bibnamefont {Binder}}, \bibinfo
  {author} {\bibfnamefont {G.~T.}\ \bibnamefont {Landi}},\ and\ \bibinfo
  {author} {\bibfnamefont {J.}~\bibnamefont {Goold}},\ }\href
  {https://doi.org/10.1103/PhysRevLett.134.220402} {\bibfield  {journal}
  {\bibinfo  {journal} {Phys. Rev. Lett.}\ }\textbf {\bibinfo {volume} {134}},\
  \bibinfo {pages} {220402} (\bibinfo {year} {2025})}\BibitemShut {NoStop}%
\bibitem [{\citenamefont {Strachan}\ \emph {et~al.}(2025)\citenamefont
  {Strachan}, \citenamefont {Purkayastha},\ and\ \citenamefont
  {Clark}}]{PhysRevLett.134.220403}%
  \BibitemOpen
  \bibfield  {author} {\bibinfo {author} {\bibfnamefont {D.~J.}\ \bibnamefont
  {Strachan}}, \bibinfo {author} {\bibfnamefont {A.}~\bibnamefont
  {Purkayastha}},\ and\ \bibinfo {author} {\bibfnamefont {S.~R.}\ \bibnamefont
  {Clark}},\ }\href {https://doi.org/10.1103/PhysRevLett.134.220403} {\bibfield
   {journal} {\bibinfo  {journal} {Phys. Rev. Lett.}\ }\textbf {\bibinfo
  {volume} {134}},\ \bibinfo {pages} {220403} (\bibinfo {year}
  {2025})}\BibitemShut {NoStop}%
\bibitem [{\citenamefont {Song}\ \emph {et~al.}(2024)\citenamefont {Song},
  \citenamefont {Liu}, \citenamefont {Zhou}, \citenamefont {Yang},\ and\
  \citenamefont {An}}]{PhysRevLett.132.090401}%
  \BibitemOpen
  \bibfield  {author} {\bibinfo {author} {\bibfnamefont {W.-L.}\ \bibnamefont
  {Song}}, \bibinfo {author} {\bibfnamefont {H.-B.}\ \bibnamefont {Liu}},
  \bibinfo {author} {\bibfnamefont {B.}~\bibnamefont {Zhou}}, \bibinfo {author}
  {\bibfnamefont {W.-L.}\ \bibnamefont {Yang}},\ and\ \bibinfo {author}
  {\bibfnamefont {J.-H.}\ \bibnamefont {An}},\ }\href
  {https://doi.org/10.1103/PhysRevLett.132.090401} {\bibfield  {journal}
  {\bibinfo  {journal} {Phys. Rev. Lett.}\ }\textbf {\bibinfo {volume} {132}},\
  \bibinfo {pages} {090401} (\bibinfo {year} {2024})}\BibitemShut {NoStop}%
\bibitem [{\citenamefont {Bai}\ and\ \citenamefont
  {An}(2020)}]{PhysRevA.102.060201}%
  \BibitemOpen
  \bibfield  {author} {\bibinfo {author} {\bibfnamefont {S.-Y.}\ \bibnamefont
  {Bai}}\ and\ \bibinfo {author} {\bibfnamefont {J.-H.}\ \bibnamefont {An}},\
  }\href {https://doi.org/10.1103/PhysRevA.102.060201} {\bibfield  {journal}
  {\bibinfo  {journal} {Phys. Rev. A}\ }\textbf {\bibinfo {volume} {102}},\
  \bibinfo {pages} {060201(R)} (\bibinfo {year} {2020})}\BibitemShut {NoStop}%
\bibitem [{\citenamefont {Santos}\ \emph {et~al.}(2019)\citenamefont {Santos},
  \citenamefont {{\ifmmode \mbox{\c{C}}\else \c{C}\fi{}}akmak}, \citenamefont
  {Campbell},\ and\ \citenamefont {Zinner}}]{PhysRevE.100.032107}%
  \BibitemOpen
  \bibfield  {author} {\bibinfo {author} {\bibfnamefont {A.~C.}\ \bibnamefont
  {Santos}}, \bibinfo {author} {\bibfnamefont {B.}~\bibnamefont {{\ifmmode
  \mbox{\c{C}}\else \c{C}\fi{}}akmak}}, \bibinfo {author} {\bibfnamefont
  {S.}~\bibnamefont {Campbell}},\ and\ \bibinfo {author} {\bibfnamefont
  {N.~T.}\ \bibnamefont {Zinner}},\ }\href
  {https://doi.org/10.1103/PhysRevE.100.032107} {\bibfield  {journal} {\bibinfo
   {journal} {Phys. Rev. E}\ }\textbf {\bibinfo {volume} {100}},\ \bibinfo
  {pages} {032107} (\bibinfo {year} {2019})}\BibitemShut {NoStop}%
\bibitem [{\citenamefont {Quach}\ and\ \citenamefont
  {Munro}(2020)}]{PhysRevApplied.14.024092}%
  \BibitemOpen
  \bibfield  {author} {\bibinfo {author} {\bibfnamefont {J.~Q.}\ \bibnamefont
  {Quach}}\ and\ \bibinfo {author} {\bibfnamefont {W.~J.}\ \bibnamefont
  {Munro}},\ }\href {https://doi.org/10.1103/PhysRevApplied.14.024092}
  {\bibfield  {journal} {\bibinfo  {journal} {Phys. Rev. Appl.}\ }\textbf
  {\bibinfo {volume} {14}},\ \bibinfo {pages} {024092} (\bibinfo {year}
  {2020})}\BibitemShut {NoStop}%
\bibitem [{\citenamefont {Lu}\ \emph {et~al.}(2025)\citenamefont {Lu},
  \citenamefont {Tian}, \citenamefont {L{\"u}},\ and\ \citenamefont
  {Shang}}]{PhysRevLett.134.180401}%
  \BibitemOpen
  \bibfield  {author} {\bibinfo {author} {\bibfnamefont {Z.-G.}\ \bibnamefont
  {Lu}}, \bibinfo {author} {\bibfnamefont {G.}~\bibnamefont {Tian}}, \bibinfo
  {author} {\bibfnamefont {X.-Y.}\ \bibnamefont {L{\"u}}},\ and\ \bibinfo
  {author} {\bibfnamefont {C.}~\bibnamefont {Shang}},\ }\href
  {https://doi.org/10.1103/PhysRevLett.134.180401} {\bibfield  {journal}
  {\bibinfo  {journal} {Phys. Rev. Lett.}\ }\textbf {\bibinfo {volume} {134}},\
  \bibinfo {pages} {180401} (\bibinfo {year} {2025})}\BibitemShut {NoStop}%
\bibitem [{\citenamefont {Malavazi}\ \emph {et~al.}(2025)\citenamefont
  {Malavazi}, \citenamefont {Sagar}, \citenamefont {Ahmadi},\ and\
  \citenamefont {Dieguez}}]{bv4w-jr6q}%
  \BibitemOpen
  \bibfield  {author} {\bibinfo {author} {\bibfnamefont {A.~H.}\ \bibnamefont
  {Malavazi}}, \bibinfo {author} {\bibfnamefont {R.}~\bibnamefont {Sagar}},
  \bibinfo {author} {\bibfnamefont {B.}~\bibnamefont {Ahmadi}},\ and\ \bibinfo
  {author} {\bibfnamefont {P.~R.}\ \bibnamefont {Dieguez}},\ }\href
  {https://doi.org/10.1103/bv4w-jr6q} {\bibfield  {journal} {\bibinfo
  {journal} {PRX Energy}\ }\textbf {\bibinfo {volume} {4}},\ \bibinfo {pages}
  {023011} (\bibinfo {year} {2025})}\BibitemShut {NoStop}%
\bibitem [{\citenamefont {Zhang}\ \emph
  {et~al.}(2026{\natexlab{a}})\citenamefont {Zhang}, \citenamefont {Song},
  \citenamefont {Dong}, \citenamefont {Song}, \citenamefont {Ye},\ and\
  \citenamefont {Wang}}]{8223-zxj4}%
  \BibitemOpen
  \bibfield  {author} {\bibinfo {author} {\bibfnamefont {S.-Y.}\ \bibnamefont
  {Zhang}}, \bibinfo {author} {\bibfnamefont {M.-L.}\ \bibnamefont {Song}},
  \bibinfo {author} {\bibfnamefont {H.-T.}\ \bibnamefont {Dong}}, \bibinfo
  {author} {\bibfnamefont {X.-K.}\ \bibnamefont {Song}}, \bibinfo {author}
  {\bibfnamefont {L.}~\bibnamefont {Ye}},\ and\ \bibinfo {author}
  {\bibfnamefont {D.}~\bibnamefont {Wang}},\ }\href
  {https://doi.org/10.1103/8223-zxj4} {\bibfield  {journal} {\bibinfo
  {journal} {Phys. Rev. A}\ }\textbf {\bibinfo {volume} {114}},\ \bibinfo
  {pages} {042221} (\bibinfo {year} {2026}{\natexlab{a}})}\BibitemShut
  {NoStop}%
\bibitem [{\citenamefont {Catalano}\ \emph {et~al.}(2024)\citenamefont
  {Catalano}, \citenamefont {Giampaolo}, \citenamefont {Morsch}, \citenamefont
  {Giovannetti},\ and\ \citenamefont {Franchini}}]{PRXQuantum.5.030319}%
  \BibitemOpen
  \bibfield  {author} {\bibinfo {author} {\bibfnamefont {A.}~\bibnamefont
  {Catalano}}, \bibinfo {author} {\bibfnamefont {S.}~\bibnamefont {Giampaolo}},
  \bibinfo {author} {\bibfnamefont {O.}~\bibnamefont {Morsch}}, \bibinfo
  {author} {\bibfnamefont {V.}~\bibnamefont {Giovannetti}},\ and\ \bibinfo
  {author} {\bibfnamefont {F.}~\bibnamefont {Franchini}},\ }\href
  {https://doi.org/10.1103/PRXQuantum.5.030319} {\bibfield  {journal} {\bibinfo
   {journal} {PRX Quantum}\ }\textbf {\bibinfo {volume} {5}},\ \bibinfo {pages}
  {030319} (\bibinfo {year} {2024})}\BibitemShut {NoStop}%
\bibitem [{\citenamefont {Mohan}\ \emph {et~al.}(2026)\citenamefont {Mohan},
  \citenamefont {Pandit}, \citenamefont {Lewenstein},\ and\ \citenamefont
  {Bera}}]{fnv6-yqmk}%
  \BibitemOpen
  \bibfield  {author} {\bibinfo {author} {\bibfnamefont {B.}~\bibnamefont
  {Mohan}}, \bibinfo {author} {\bibfnamefont {T.}~\bibnamefont {Pandit}},
  \bibinfo {author} {\bibfnamefont {M.}~\bibnamefont {Lewenstein}},\ and\
  \bibinfo {author} {\bibfnamefont {M.~N.}\ \bibnamefont {Bera}},\ }\href
  {https://doi.org/10.1103/fnv6-yqmk} {\bibfield  {journal} {\bibinfo
  {journal} {PRX Quantum}\ }\textbf {\bibinfo {volume} {7}},\ \bibinfo {pages}
  {033057} (\bibinfo {year} {2026})}\BibitemShut {NoStop}%
\bibitem [{\citenamefont {Zhao}(2026)}]{8yfq-dcvx}%
  \BibitemOpen
  \bibfield  {author} {\bibinfo {author} {\bibfnamefont {S.-C.}\ \bibnamefont
  {Zhao}},\ }\href {https://doi.org/10.1103/8yfq-dcvx} {\bibfield  {journal}
  {\bibinfo  {journal} {Phys. Rev. A}\ }\textbf {\bibinfo {volume} {114}},\
  \bibinfo {pages} {023106} (\bibinfo {year} {2026})}\BibitemShut {NoStop}%
\bibitem [{\citenamefont {Peng}\ \emph {et~al.}(2026)\citenamefont {Peng},
  \citenamefont {Zhao}, \citenamefont {Luo},\ and\ \citenamefont
  {Zhuang}}]{PENG2026131462}%
  \BibitemOpen
  \bibfield  {author} {\bibinfo {author} {\bibfnamefont {Z.-Y.}\ \bibnamefont
  {Peng}}, \bibinfo {author} {\bibfnamefont {S.-C.}\ \bibnamefont {Zhao}},
  \bibinfo {author} {\bibfnamefont {L.}~\bibnamefont {Luo}},\ and\ \bibinfo
  {author} {\bibfnamefont {N.-Y.}\ \bibnamefont {Zhuang}},\ }\href
  {https://doi.org/https://doi.org/10.1016/j.physa.2026.131462} {\bibfield
  {journal} {\bibinfo  {journal} {Physica A}\ }\textbf {\bibinfo {volume}
  {689}},\ \bibinfo {pages} {131462} (\bibinfo {year} {2026})}\BibitemShut
  {NoStop}%
\bibitem [{\citenamefont {Song}\ \emph
  {et~al.}(2026{\natexlab{b}})\citenamefont {Song}, \citenamefont {Wei},
  \citenamefont {Chen}, \citenamefont {Yang}, \citenamefont {Liu},\ and\
  \citenamefont {Pan}}]{SONG2026132092}%
  \BibitemOpen
  \bibfield  {author} {\bibinfo {author} {\bibfnamefont {Y.}~\bibnamefont
  {Song}}, \bibinfo {author} {\bibfnamefont {Z.}~\bibnamefont {Wei}}, \bibinfo
  {author} {\bibfnamefont {J.}~\bibnamefont {Chen}}, \bibinfo {author}
  {\bibfnamefont {X.}~\bibnamefont {Yang}}, \bibinfo {author} {\bibfnamefont
  {Y.}~\bibnamefont {Liu}},\ and\ \bibinfo {author} {\bibfnamefont
  {L.}~\bibnamefont {Pan}},\ }\href
  {https://doi.org/https://doi.org/10.1016/j.physa.2026.132092} {\bibfield
  {journal} {\bibinfo  {journal} {Physica A}\ }\textbf {\bibinfo {volume}
  {702}},\ \bibinfo {pages} {132092} (\bibinfo {year}
  {2026}{\natexlab{b}})}\BibitemShut {NoStop}%
\bibitem [{\citenamefont {Joshi}\ \emph {et~al.}(2024)\citenamefont {Joshi},
  \citenamefont {Franke}, \citenamefont {Rath}, \citenamefont {Ares},
  \citenamefont {Murciano}, \citenamefont {Kranzl}, \citenamefont {Blatt},
  \citenamefont {Zoller}, \citenamefont {Vermersch}, \citenamefont {Calabrese},
  \citenamefont {Roos},\ and\ \citenamefont {Joshi}}]{PhysRevLett.133.010402}%
  \BibitemOpen
  \bibfield  {author} {\bibinfo {author} {\bibfnamefont {L.~K.}\ \bibnamefont
  {Joshi}}, \bibinfo {author} {\bibfnamefont {J.}~\bibnamefont {Franke}},
  \bibinfo {author} {\bibfnamefont {A.}~\bibnamefont {Rath}}, \bibinfo {author}
  {\bibfnamefont {F.}~\bibnamefont {Ares}}, \bibinfo {author} {\bibfnamefont
  {S.}~\bibnamefont {Murciano}}, \bibinfo {author} {\bibfnamefont
  {F.}~\bibnamefont {Kranzl}}, \bibinfo {author} {\bibfnamefont
  {R.}~\bibnamefont {Blatt}}, \bibinfo {author} {\bibfnamefont
  {P.}~\bibnamefont {Zoller}}, \bibinfo {author} {\bibfnamefont
  {B.}~\bibnamefont {Vermersch}}, \bibinfo {author} {\bibfnamefont
  {P.}~\bibnamefont {Calabrese}}, \bibinfo {author} {\bibfnamefont {C.~F.}\
  \bibnamefont {Roos}},\ and\ \bibinfo {author} {\bibfnamefont {M.~K.}\
  \bibnamefont {Joshi}},\ }\href
  {https://doi.org/10.1103/PhysRevLett.133.010402} {\bibfield  {journal}
  {\bibinfo  {journal} {Phys. Rev. Lett.}\ }\textbf {\bibinfo {volume} {133}},\
  \bibinfo {pages} {010402} (\bibinfo {year} {2024})}\BibitemShut {NoStop}%
\bibitem [{\citenamefont {Chatterjee}\ \emph {et~al.}(2023)\citenamefont
  {Chatterjee}, \citenamefont {Takada},\ and\ \citenamefont
  {Hayakawa}}]{PhysRevLett.131.080402}%
  \BibitemOpen
  \bibfield  {author} {\bibinfo {author} {\bibfnamefont {A.~K.}\ \bibnamefont
  {Chatterjee}}, \bibinfo {author} {\bibfnamefont {S.}~\bibnamefont {Takada}},\
  and\ \bibinfo {author} {\bibfnamefont {H.}~\bibnamefont {Hayakawa}},\ }\href
  {https://doi.org/10.1103/PhysRevLett.131.080402} {\bibfield  {journal}
  {\bibinfo  {journal} {Phys. Rev. Lett.}\ }\textbf {\bibinfo {volume} {131}},\
  \bibinfo {pages} {080402} (\bibinfo {year} {2023})}\BibitemShut {NoStop}%
\bibitem [{\citenamefont {Moroder}\ \emph {et~al.}(2024)\citenamefont
  {Moroder}, \citenamefont {Culhane}, \citenamefont {Zawadzki},\ and\
  \citenamefont {Goold}}]{PhysRevLett.133.140404}%
  \BibitemOpen
  \bibfield  {author} {\bibinfo {author} {\bibfnamefont {M.}~\bibnamefont
  {Moroder}}, \bibinfo {author} {\bibfnamefont {O.}~\bibnamefont {Culhane}},
  \bibinfo {author} {\bibfnamefont {K.}~\bibnamefont {Zawadzki}},\ and\
  \bibinfo {author} {\bibfnamefont {J.}~\bibnamefont {Goold}},\ }\href
  {https://doi.org/10.1103/PhysRevLett.133.140404} {\bibfield  {journal}
  {\bibinfo  {journal} {Phys. Rev. Lett.}\ }\textbf {\bibinfo {volume} {133}},\
  \bibinfo {pages} {140404} (\bibinfo {year} {2024})}\BibitemShut {NoStop}%
\bibitem [{\citenamefont {Zhang}\ \emph
  {et~al.}(2026{\natexlab{b}})\citenamefont {Zhang}, \citenamefont {Luo},\ and\
  \citenamefont {Wu}}]{zjdz-rqqd}%
  \BibitemOpen
  \bibfield  {author} {\bibinfo {author} {\bibfnamefont {Z.-Z.}\ \bibnamefont
  {Zhang}}, \bibinfo {author} {\bibfnamefont {H.-G.}\ \bibnamefont {Luo}},\
  and\ \bibinfo {author} {\bibfnamefont {W.}~\bibnamefont {Wu}},\ }\href
  {https://doi.org/10.1103/zjdz-rqqd} {\bibfield  {journal} {\bibinfo
  {journal} {Phys. Rev. Lett.}\ }\textbf {\bibinfo {volume} {136}},\ \bibinfo
  {pages} {210402} (\bibinfo {year} {2026}{\natexlab{b}})}\BibitemShut
  {NoStop}%
\bibitem [{\citenamefont {Chatterjee}\ \emph {et~al.}(2024)\citenamefont
  {Chatterjee}, \citenamefont {Takada},\ and\ \citenamefont
  {Hayakawa}}]{PhysRevA.110.022213}%
  \BibitemOpen
  \bibfield  {author} {\bibinfo {author} {\bibfnamefont {A.~K.}\ \bibnamefont
  {Chatterjee}}, \bibinfo {author} {\bibfnamefont {S.}~\bibnamefont {Takada}},\
  and\ \bibinfo {author} {\bibfnamefont {H.}~\bibnamefont {Hayakawa}},\ }\href
  {https://doi.org/10.1103/PhysRevA.110.022213} {\bibfield  {journal} {\bibinfo
   {journal} {Phys. Rev. A}\ }\textbf {\bibinfo {volume} {110}},\ \bibinfo
  {pages} {022213} (\bibinfo {year} {2024})}\BibitemShut {NoStop}%
\bibitem [{\citenamefont {Mpemba}\ and\ \citenamefont
  {Osborne}(1969)}]{EBMpemba_1969}%
  \BibitemOpen
  \bibfield  {author} {\bibinfo {author} {\bibfnamefont {E.~B.}\ \bibnamefont
  {Mpemba}}\ and\ \bibinfo {author} {\bibfnamefont {D.~G.}\ \bibnamefont
  {Osborne}},\ }\href {https://doi.org/10.1088/0031-9120/4/3/312} {\bibfield
  {journal} {\bibinfo  {journal} {Physics Education}\ }\textbf {\bibinfo
  {volume} {4}},\ \bibinfo {pages} {172} (\bibinfo {year} {1969})}\BibitemShut
  {NoStop}%
\bibitem [{\citenamefont {Ferreri}\ \emph {et~al.}(2024)\citenamefont
  {Ferreri}, \citenamefont {Bruschi},\ and\ \citenamefont
  {Wilhelm}}]{PhysRevResearch.6.033204}%
  \BibitemOpen
  \bibfield  {author} {\bibinfo {author} {\bibfnamefont {A.}~\bibnamefont
  {Ferreri}}, \bibinfo {author} {\bibfnamefont {D.~E.}\ \bibnamefont
  {Bruschi}},\ and\ \bibinfo {author} {\bibfnamefont {F.~K.}\ \bibnamefont
  {Wilhelm}},\ }\href {https://doi.org/10.1103/PhysRevResearch.6.033204}
  {\bibfield  {journal} {\bibinfo  {journal} {Phys. Rev. Res.}\ }\textbf
  {\bibinfo {volume} {6}},\ \bibinfo {pages} {033204} (\bibinfo {year}
  {2024})}\BibitemShut {NoStop}%
\bibitem [{\citenamefont {Sapui}\ \emph {et~al.}(2026)\citenamefont {Sapui},
  \citenamefont {Konar},\ and\ \citenamefont
  {Sen~(De)}}]{Sapui2026ErgotropicMC}%
  \BibitemOpen
  \bibfield  {author} {\bibinfo {author} {\bibfnamefont {T.}~\bibnamefont
  {Sapui}}, \bibinfo {author} {\bibfnamefont {T.~K.}\ \bibnamefont {Konar}},\
  and\ \bibinfo {author} {\bibfnamefont {A.}~\bibnamefont {Sen~(De)}},\ }\href
  {https://doi.org/10.1088/2058-9565/ae9181} {\bibfield  {journal} {\bibinfo
  {journal} {Quantum Science and Technology}\ }\textbf {\bibinfo {volume}
  {11}},\ \bibinfo {pages} {045004} (\bibinfo {year} {2026})}\BibitemShut
  {NoStop}%
\bibitem [{\citenamefont {Xu}\ \emph {et~al.}(2026)\citenamefont {Xu},
  \citenamefont {Zhang}, \citenamefont {Zhu}, \citenamefont {Li}, \citenamefont
  {Qin},\ and\ \citenamefont {Liu}}]{msh1-b1cc}%
  \BibitemOpen
  \bibfield  {author} {\bibinfo {author} {\bibfnamefont {K.}~\bibnamefont
  {Xu}}, \bibinfo {author} {\bibfnamefont {J.-H.}\ \bibnamefont {Zhang}},
  \bibinfo {author} {\bibfnamefont {H.-J.}\ \bibnamefont {Zhu}}, \bibinfo
  {author} {\bibfnamefont {H.-G.}\ \bibnamefont {Li}}, \bibinfo {author}
  {\bibfnamefont {W.}~\bibnamefont {Qin}},\ and\ \bibinfo {author}
  {\bibfnamefont {W.-M.}\ \bibnamefont {Liu}},\ }\href
  {https://doi.org/10.1103/msh1-b1cc} {\bibfield  {journal} {\bibinfo
  {journal} {Phys. Rev. A}\ }\textbf {\bibinfo {volume} {113}},\ \bibinfo
  {pages} {022615} (\bibinfo {year} {2026})}\BibitemShut {NoStop}%
\bibitem [{\citenamefont {Menczel}\ \emph {et~al.}(2024)\citenamefont
  {Menczel}, \citenamefont {Funo}, \citenamefont {Cirio}, \citenamefont
  {Lambert},\ and\ \citenamefont {Nori}}]{PhysRevResearch.6.033237}%
  \BibitemOpen
  \bibfield  {author} {\bibinfo {author} {\bibfnamefont {P.}~\bibnamefont
  {Menczel}}, \bibinfo {author} {\bibfnamefont {K.}~\bibnamefont {Funo}},
  \bibinfo {author} {\bibfnamefont {M.}~\bibnamefont {Cirio}}, \bibinfo
  {author} {\bibfnamefont {N.}~\bibnamefont {Lambert}},\ and\ \bibinfo {author}
  {\bibfnamefont {F.}~\bibnamefont {Nori}},\ }\href
  {https://doi.org/10.1103/PhysRevResearch.6.033237} {\bibfield  {journal}
  {\bibinfo  {journal} {Phys. Rev. Res.}\ }\textbf {\bibinfo {volume} {6}},\
  \bibinfo {pages} {033237} (\bibinfo {year} {2024})}\BibitemShut {NoStop}%
\bibitem [{\citenamefont {Huang}\ \emph {et~al.}(2026)\citenamefont {Huang},
  \citenamefont {Park}, \citenamefont {Chan},\ and\ \citenamefont
  {Lin}}]{qfkp-jc7s}%
  \BibitemOpen
  \bibfield  {author} {\bibinfo {author} {\bibfnamefont {Z.}~\bibnamefont
  {Huang}}, \bibinfo {author} {\bibfnamefont {G.}~\bibnamefont {Park}},
  \bibinfo {author} {\bibfnamefont {G.~K.-L.}\ \bibnamefont {Chan}},\ and\
  \bibinfo {author} {\bibfnamefont {L.}~\bibnamefont {Lin}},\ }\href
  {https://doi.org/10.1103/qfkp-jc7s} {\bibfield  {journal} {\bibinfo
  {journal} {Phys. Rev. Lett.}\ }\textbf {\bibinfo {volume} {136}},\ \bibinfo
  {pages} {090403} (\bibinfo {year} {2026})}\BibitemShut {NoStop}%
\bibitem [{\citenamefont {Kozin}\ \emph {et~al.}(2024)\citenamefont {Kozin}
  \emph {et~al.}}]{kozin2024quantum}%
  \BibitemOpen
  \bibfield  {author} {\bibinfo {author} {\bibfnamefont {V.~K.}\ \bibnamefont
  {Kozin}} \emph {et~al.},\ }\href
  {https://doi.org/10.1103/PhysRevResearch.6.033188} {\bibfield  {journal}
  {\bibinfo  {journal} {Phys. Rev. Research}\ }\textbf {\bibinfo {volume}
  {6}},\ \bibinfo {pages} {033188} (\bibinfo {year} {2024})}\BibitemShut
  {NoStop}%
\bibitem [{\citenamefont {Romero}\ \emph {et~al.}(2009)\citenamefont {Romero},
  \citenamefont {Garc{\'{\i}}a-Ripoll},\ and\ \citenamefont
  {Solano}}]{PhysRevLett.102.173602}%
  \BibitemOpen
  \bibfield  {author} {\bibinfo {author} {\bibfnamefont {G.}~\bibnamefont
  {Romero}}, \bibinfo {author} {\bibfnamefont {J.~J.}\ \bibnamefont
  {Garc{\'{\i}}a-Ripoll}},\ and\ \bibinfo {author} {\bibfnamefont
  {E.}~\bibnamefont {Solano}},\ }\href
  {https://doi.org/10.1103/PhysRevLett.102.173602} {\bibfield  {journal}
  {\bibinfo  {journal} {Phys. Rev. Lett.}\ }\textbf {\bibinfo {volume} {102}},\
  \bibinfo {pages} {173602} (\bibinfo {year} {2009})}\BibitemShut {NoStop}%
\bibitem [{\citenamefont {Parra-Rodriguez}\ \emph {et~al.}(2018)\citenamefont
  {Parra-Rodriguez}, \citenamefont {Rico}, \citenamefont {Solano},\ and\
  \citenamefont {Egusquiza}}]{parra2018quantum}%
  \BibitemOpen
  \bibfield  {author} {\bibinfo {author} {\bibfnamefont {A.}~\bibnamefont
  {Parra-Rodriguez}}, \bibinfo {author} {\bibfnamefont {E.}~\bibnamefont
  {Rico}}, \bibinfo {author} {\bibfnamefont {E.}~\bibnamefont {Solano}},\ and\
  \bibinfo {author} {\bibfnamefont {I.~L.}\ \bibnamefont {Egusquiza}},\ }\href
  {https://doi.org/10.1088/2058-9565/aab1ba} {\bibfield  {journal} {\bibinfo
  {journal} {Quantum Science and Technology}\ }\textbf {\bibinfo {volume}
  {3}},\ \bibinfo {pages} {024012} (\bibinfo {year} {2018})}\BibitemShut
  {NoStop}%
\bibitem [{\citenamefont {Jaynes}\ and\ \citenamefont
  {Cummings}(1963)}]{1443594}%
  \BibitemOpen
  \bibfield  {author} {\bibinfo {author} {\bibfnamefont {E.}~\bibnamefont
  {Jaynes}}\ and\ \bibinfo {author} {\bibfnamefont {F.}~\bibnamefont
  {Cummings}},\ }\href {https://doi.org/10.1109/PROC.1963.1664} {\bibfield
  {journal} {\bibinfo  {journal} {Proceedings of the IEEE}\ }\textbf {\bibinfo
  {volume} {51}},\ \bibinfo {pages} {89} (\bibinfo {year} {1963})}\BibitemShut
  {NoStop}%
\bibitem [{\citenamefont {Mena}\ \emph {et~al.}(2025)\citenamefont {Mena},
  \citenamefont {Khodadad}, \citenamefont {Zeng},\ and\ \citenamefont
  {Hanna}}]{10.1021/acs.jctc.5c01457}%
  \BibitemOpen
  \bibfield  {author} {\bibinfo {author} {\bibfnamefont {H.}~\bibnamefont
  {Mena}}, \bibinfo {author} {\bibfnamefont {Z.}~\bibnamefont {Khodadad}},
  \bibinfo {author} {\bibfnamefont {T.}~\bibnamefont {Zeng}},\ and\ \bibinfo
  {author} {\bibfnamefont {G.}~\bibnamefont {Hanna}},\ }\href
  {https://doi.org/10.1021/acs.jctc.5c01457} {\bibfield  {journal} {\bibinfo
  {journal} {J. Chem. Theory and Computation}\ }\textbf {\bibinfo {volume}
  {21}},\ \bibinfo {pages} {12443} (\bibinfo {year} {2025})}\BibitemShut
  {NoStop}%
\end{thebibliography}%
\bibliographystyle{apsrev4-2}

\end{document}